\documentclass[letterpaper,twocolumn,11pt]{article}

\usepackage[T1]{fontenc}
\usepackage[utf8]{inputenc}
\usepackage{mathptmx}            
\usepackage[letterpaper,textwidth=7in,textheight=9in,columnsep=0.33in]{geometry}
\usepackage{amsmath,amssymb}
\usepackage{amsthm}
\theoremstyle{plain}
\newtheorem{Proposition}{Proposition}
\usepackage{graphicx}
\usepackage[table,dvipsnames]{xcolor}
\usepackage{booktabs,array,tabularx,multirow}
\usepackage{balance}
\usepackage{enumitem}
\usepackage{siunitx}
\usepackage{algorithm}
\usepackage{algpseudocode}
\usepackage{tikz}
\usetikzlibrary{arrows.meta,shapes.geometric,positioning,calc,fit,backgrounds,patterns}
\usepackage[framemethod=TikZ]{mdframed}
\usepackage[most]{tcolorbox}
\usepackage[labelfont=bf,font=small]{caption}
\usepackage{morefloats}
\usepackage{stfloats}
\usepackage{changepage}
\usepackage{url}
\usepackage{xurl}
\usepackage[hidelinks]{hyperref}

\usepackage[compact]{titlesec}
\titleformat{\section}{\large\bfseries}{\thesection}{0.6em}{}
\titleformat{\subsection}{\normalsize\bfseries}{\thesubsection}{0.5em}{}
\titleformat{\subsubsection}{\normalsize\bfseries\itshape}{\thesubsubsection}{0.5em}{}

\newcommand{\sYes}{Full}
\newcommand{\sNo}{None}
\newcommand{\sPart}{Partial}

\newcommand{\Crit}{\textbf{Critical}}
\newcommand{\Highb}{High}
\newcommand{\Medb}{Medium}
\newcommand{\hdr}[1]{\textbf{#1}}
\definecolor{zebra}{gray}{0.94}
\definecolor{tblhead}{RGB}{222,230,242}
\newcommand{\headrow}{\rowcolor{tblhead}}
\newcolumntype{N}{S[table-format=1.2,detect-weight,mode=text]}

\definecolor{propfill}{RGB}{233,240,238}
\definecolor{propframe}{RGB}{66,118,110}
\newtcolorbox{propbox}[1][]{enhanced,colback=propfill,colframe=propframe,arc=3mm,
  boxrule=0.6pt,left=4mm,right=4mm,top=2.5mm,bottom=2.5mm,
  fonttitle=\bfseries\footnotesize,coltitle=white,colbacktitle=propframe,#1}

\newcommand{\authorcontributions}[1]{}
\newcommand{\funding}[1]{\par\vspace{0.6\baselineskip}\noindent\textbf{Funding.} #1}
\newcommand{\dataavailability}[1]{\par\vspace{0.6\baselineskip}\noindent\textbf{Data availability.} #1}
\newcommand{\conflictsofinterest}[1]{\par\vspace{0.6\baselineskip}\noindent\textbf{Conflicts of interest.} #1}
\newcommand{\reftitle}[1]{}

\begin{document}

\twocolumn[{%
\begin{@twocolumnfalse}
\vspace{0.15in}
\begin{center}
{\LARGE\bfseries LASER: Layered Assessment of Supply-Chain Exposure and\\[2pt]
Recovery for Critical Energy Systems\par}
\vspace{14pt}
{\large S~M~Zia~Ur~Rashid\textsuperscript{1,*}\quad Suman~Rath\textsuperscript{1}\quad Vivek~Kumar~Singh\textsuperscript{2}\par}
\vspace{8pt}
{\normalsize
\textsuperscript{1}Department of Electrical and Computer Engineering, The University of Tulsa, Tulsa, OK 74104, USA\\
\textsuperscript{2}Cybersecurity Research Center, National Laboratory of the Rockies (NLR), Golden, CO 80401, USA\\[2pt]
\texttt{\{ziaur-rashid, suman-rath\}@utulsa.edu}\quad\texttt{vivekkumar.singh@nlr.gov}\\[2pt]
\textsuperscript{*}Correspondence: \texttt{ziaur-rashid@utulsa.edu}\par}
\end{center}
\vspace{10pt}
\begin{center}\textbf{\large Abstract}\end{center}
\begin{adjustwidth}{0.4in}{0.4in}
\noindent Critical energy systems increasingly operate as Industrial Internet of Things (IIoT) systems whose supply chains span field devices, operational-technology platforms, control-center applications, and cloud artificial intelligence (AI) services. Deciding which part of that stack to review first is a prioritization problem that existing governance, threat-modeling, and risk-quantification instruments address only in part, since they score vulnerabilities rather than assets, presuppose AI, or require probability and loss estimates that early screening cannot yet support. This paper proposes and illustrates LASER (Layered Assessment of Supply-chain Exposure and Recovery), an asset-level screening protocol that assigns each asset to one of five IIoT-to-cloud layers and scores it on five risk dimensions and one resilience dimension against constructed-scale anchors recorded with their evidence class. The inherent-exposure tier, a weighted geometric aggregate, governs assurance attention; recovery posture is reported on a separate axis that cannot lower that tier; and a non-compensatory override forces review whenever a level-5 impact, autonomy, or propagation score would otherwise be averaged away. Autonomy is defined by the decision authority a compromise could exercise rather than by the presence of AI, placing conventional automation and AI-enabled systems on one scale. We examine the protocol on a five-layer case study, outcome-aware retrospectives of the SolarWinds, Triton, and Pipedream scenarios, and a full input-space enumeration, across which the exposure and recovery-adjusted bands differ for 27.8\% of enumerated profiles. LASER forms assurance-review cohorts and escalation cases rather than estimating compromise probability or loss, and assessor agreement and operational usefulness remain to be established.
\end{adjustwidth}
\vspace{6pt}
\noindent\textbf{Keywords:} artificial intelligence; cyber-physical systems; power system security; risk management; supply chains
\vspace{16pt}
\end{@twocolumnfalse}
}]

\section{Introduction}
Critical energy systems have become Industrial Internet of Things (IIoT) systems in practice. Utilities operate fleets of smart meters, intelligent electronic devices, phasor measurement units, substation gateways, and edge analytics nodes whose telemetry now reaches cloud services that support forecasting, anomaly detection, and distributed energy resource coordination. The U.S. Department of Energy identifies compromise of the artificial intelligence (AI) software supply chain among the principal AI risk classes for the sector \cite{doe_report} and has issued supply chain cybersecurity principles for energy vendors and operators \cite{doe_principles}. Separately, a joint advisory from CISA, NSA, and FBI documents state-sponsored pre-positioning inside U.S. critical infrastructure networks \cite{cisa_volttyphoon}.

The difficulty facing a utility is one of prioritization rather than awareness. Individual assets depend on field-resident firmware, vendor-managed control platforms, cloud services, and the suppliers behind each. Consequently, security teams operating under NERC CIP-013 obligations \cite{nerc_cip013} must decide which part of that stack receives assurance review first.
Existing instruments serve distinct purposes, with the Common Vulnerability Scoring System (CVSS)~\cite{cvss4} scoring vulnerability severity, FAIR \cite{fair_book} quantifying loss exposure, and NIST SP 800-30 \cite{nist_sp80030} structuring risk assessment. FAIR operates at the scenario or asset level and prioritizes loss exposure, yet it asks for probability and loss estimates that early supply-chain assurance screening often cannot yet support. None of these instruments localizes its result to an operational layer, or keeps dependency exposure, adversary activity, and recovery posture as separately reported dimensions. CVSS v4, for instance, separates base, threat, environmental, and supplemental metric groups. The distinction is therefore not that such schemes lack separately reported information, but that their assessment unit is a vulnerability and their purpose is severity, not an asset-level, layer-localized assurance-priority signal. Because utilities nonetheless repurpose exploitability-based vulnerability scoring for assurance prioritization, Section~\ref{sec:baseline} reports an asset-level baseline built from CVSS, EPSS, and the CISA Known Exploited Vulnerabilities (KEV) catalog and illustrates where its ordering of the documented threat scenarios differs from the layered, consequence-based one. NIST SP 800-161 \cite{nist_sp800161} and IEC 62443 \cite{iec62443} address supply-chain and industrial-control security without a dimension dedicated to cloud-resident AI services, which they treat as general vendor risk. Taxonomies from the AI security community, among them the OWASP LLM guidance \cite{owasp_llm}, MAESTRO \cite{maestro_full}, and MITRE ATLAS \cite{atlas_case}, catalog attack patterns without producing a signal tied to where consequences land. Metrics organized around AI also presume its presence, leaving autonomous conventional automation such as automated protection relays without a comparable score on the same scale. Consequence-driven engineering practice does assess conventional automation by physical consequence \cite{cce}, yet no existing instrument places AI-enabled and conventional automation on a single compromise-inherited authority scale with a layer-localized, two-axis exposure and recovery output.

Few reviewed approaches jointly provide the capabilities required for assurance-review prioritization, namely localization of risk to an operational layer, an assumption-explicit aggregation rule, and a single consequence-and-autonomy scale that applies to AI-enabled and conventional automation alike. We develop LASER (Layered Assessment of Supply-chain Exposure and Recovery) to provide that combination. Its contributions are as follows.
\begin{enumerate}[leftmargin=1.4em,itemsep=2pt]
\item We develop LASER, a layered, asset-level screening protocol that assigns each asset to one of five IIoT-to-cloud layers, crosswalked to the Purdue model~\cite{purdue} and IEC 62443~\cite{iec62443}, and scored against constructed-scale anchors recorded with their evidence class.
\item We define autonomy by the decision authority a compromise could exercise rather than by the presence of AI, which places conventional automation and AI-enabled systems on a common scale.
\item We adopt a two-axis decision structure in which a weighted geometric aggregate sets the exposure tier, a bounded resilience modifier refines within-tier priority, and a non-compensatory override escalates any level-5 impact, autonomy, or propagation score.
\item We characterize the method analytically, through sensitivity analyses and a full input-space enumeration, and illustrate it on a case study and three outcome-aware retrospectives, presenting these as properties and illustration rather than operational validation.
\end{enumerate}

Layer assignment fixes the context in which an asset is assessed but is not an input to the score, as Section~\ref{sec:scoring} makes explicit. Section~\ref{sec:related} reviews related work, Section~\ref{sec:framework} presents the threat and layer models, Section~\ref{sec:scoring} develops the scoring method, Section~\ref{sec:cases} reports the evaluation, and Sections~\ref{sec:discussion} and \ref{sec:conclusion} discuss and conclude.

\section{State of the Art and Related Work}
\label{sec:related}
Electricity systems are conventionally described in terms of generation, transmission, distribution, and retail supply chains, but in practice these physical layers are inseparable from a digital substrate of IIoT field devices, substation automation, control-center applications, and cloud analytics. IIoT devices sit at the boundary of the physical and digital domains because their firmware, secure elements, and communication stacks are themselves supplied through multi-tier vendor relationships \cite{nist_ir8259,iec62443}. Surveys of cyber-physical system security document this expanding IIoT attack surface \cite{yu2023cps}.

Cyber-physical risk assessment for power systems rests on a substantial classical foundation. Ten et al.\ introduced quantitative vulnerability assessment for supervisory control and data acquisition (SCADA) systems using attack trees \cite{ten2008vulnerability}, false data injection against state estimation established the canonical grid-specific attack class \cite{liu2011fdi}, and Sun et al.\ surveyed power grid cybersecurity across detection, protection, and response \cite{sun2018survey}. These works quantify risk to specific control functions but do not explicitly model the supply-chain and cloud or AI-service dependencies that the present framework emphasizes. LASER differs from the cited attack-tree approach in its assessment unit and aggregation rule. In the formulation of Ten et al., attack trees compose across adversary \emph{paths} with minimum or maximum operators, so their result depends on the completeness of that enumeration and typically answers for a least-cost route to a goal. LASER instead aggregates constructed positive value encodings across the assessed asset's dimensions with a weighted geometric composite, without requiring enumeration of adversarial paths for its scoring rule (though it cannot express a particular intrusion sequence) and identifying which assets warrant further assurance assessment before any path is known. The two are complementary, since an attack-tree analysis of a layer identified as Critical is a natural next step rather than an alternative to the ranking. Governance frameworks operate above them. The Department of Energy groups AI risks into unintentional failure, adversarial attacks, hostile use, and supply chain compromise \cite{doe_report}, and its 2024 supply chain cybersecurity principles set shared expectations for energy suppliers and end users \cite{doe_principles}. NERC prescribes a supply chain lifecycle of identification, assessment, mitigation, and monitoring \cite{nerc_cip013}, while NIST SP 800-161 \cite{nist_sp800161}, NIST IR 8259 \cite{nist_ir8259}, NIST Cybersecurity Framework 2.0 \cite{nist_csf2}, NIST AI RMF \cite{nist_airmf}, and IEC 62443 \cite{iec62443} address adjacent supply chain, IoT device, enterprise, AI, and industrial control concerns.

\begin{table*}[ht!]
\centering
\caption{Comparison with adjacent frameworks; Full, Partial, and None denote the level of support for a capability.}
\label{tab:comparison}

\setlength{\tabcolsep}{2.7pt}
\renewcommand{\arraystretch}{1.2}
\footnotesize

\begin{tabularx}{\textwidth}{@{} l c c c >{\raggedright\arraybackslash}X @{}}
\toprule
\headrow
\textbf{Framework} &
\textbf{Energy Layer} &
\textbf{AI Supply Chain} &
\textbf{Prioritization} &
\textbf{Scope \& Limitations relative to LASER} \\
\midrule

NERC CIP-013 \cite{nerc_cip013} & \sYes & \sPart & \sPart & 
Governance \& compliance; lacks layer-localized metrics. \\
\rowcolor{black!5} 

NIST SP 800-161 \cite{nist_sp800161} & \sPart & \sPart & \sPart & 
General supply chain; lacks IIoT-to-cloud AI focus. \\

IEC 62443 \cite{iec62443} & \sYes & \sNo & \sPart & 
IACS controls; omits cloud/AI supply-chain scoring. \\
\rowcolor{black!5}

OWASP AI/LLM \cite{owasp_ai_exchange,owasp_llm} & \sNo & \sYes & \sNo & 
AI controls; lacks energy-layer structuring. \\

MAESTRO \cite{maestro_full} & \sNo & \sYes & \sNo & 
Agentic threat modeling; no asset-priority aggregation. \\
\rowcolor{black!5}

MITRE ATLAS \cite{atlas_case} & \sNo & \sYes & \sNo & 
Threat knowledge base; no asset-priority aggregation. \\

\textbf{LASER (this work)} & \sYes & \sYes & \sYes & 
\textbf{Semi-quantitative prioritization; non-probabilistic.} \\
\bottomrule
\end{tabularx}
\end{table*}

Work on machine learning supply chain security documents vulnerability at model and data levels, including backdoors implanted through the model supply chain \cite{gu2019badnets}, dataset poisoning at web scale \cite{goldblum2022dataset,carlini2024webscale}, federated learning poisoning that defeats Byzantine-robust aggregation \cite{fang2020fl}, and indirect prompt injection against LLM-integrated applications \cite{greshake2023injection}. The same community supplies taxonomies and control catalogs \cite{owasp_ai_exchange,owasp_llm,maestro_full,atlas_case}, and surveys characterize attack surfaces in IoT-based smart grids \cite{zhang2024vulnerability} and supply chain APTs in IoT \cite{tan2025apt}. Federated learning, attractive in IIoT-rich deployments \cite{nguyen2021flsurvey,su2022securefl}, adds an aggregator-side surface of its own.

The methodological core of LASER, a weighted aggregation of several risk dimensions into a priority ordering, places it alongside two further bodies of work that the governance frameworks above do not cover. The first is cyber risk quantification and structured risk assessment for industrial control systems. FAIR decomposes loss into frequency and magnitude \cite{fair_book}, Cherdantseva et al.\ survey risk assessment methods for SCADA systems and note their uneven treatment of consequence and recovery \cite{cherdantseva2016scada}, and Ganin et al.\ formulate cybersecurity risk as a multi-criteria decision problem \cite{ganin2020multicriteria}. Closest to the present aim is the consequence-first tradition in critical-infrastructure engineering. Consequence-driven Cyber-informed Engineering (CCE) and the broader Cyber-Informed Engineering strategy prioritize the functions and assets whose compromise would cause the most severe physical consequences, and they are deliberately technology-agnostic rather than organized around AI \cite{cce,cie_strategy}. MITRE Crown Jewels Analysis likewise identifies the assets most essential to mission success \cite{mitre_cja}. LASER shares their consequence-first, asset-level stance but differs in two respects, scoring AI-enabled and conventional automation on one compromise-inherited authority scale and emitting a rule-based, layer-localized ordinal tier with a separate recovery axis rather than an expert-led engagement narrative. The FAIR Controls Analytics Model extends loss-exposure quantification toward control effectiveness and investment \cite{faircam}, a question LASER deliberately leaves outside its screening scope. The second is multi-criteria decision analysis, whose aggregation operators are the natural comparators for the LASER Priority Score. The analytic hierarchy process derives weights from pairwise comparison and uses a weighted average over criteria \cite{saaty1980ahp}, while TOPSIS \cite{hwang1981topsis} and PROMETHEE \cite{brans1985promethee} rank alternatives by distance to ideal points and by pairwise outranking. LASER uses a compensatory geometric aggregation supplemented by the explicit non-compensatory override of Section~\ref{sec:veto}, and it fixes the criteria and anchors to the energy supply chain rather than eliciting them per decision. It differs from the quantification methods in producing a layer-localized ordinal tier rather than a probability or a loss distribution. These comparisons locate the contribution more precisely than the governance frameworks alone.

Table~\ref{tab:comparison} positions LASER against representative frameworks descriptively. Existing governance frameworks provide controls, lifecycle practices, and threat knowledge but do not themselves produce an asset-level, layer-localized assurance-priority signal, whereas AI-security taxonomies identify model, data, and agentic attack surfaces without locating their operational consequences in the energy stack. LASER is a complementary aggregation and localization layer that consumes these frameworks' evidence rather than replacing them. In Table~\ref{tab:comparison}, None means a capability is outside a framework's stated scope rather than a deficiency, and several of these frameworks are prerequisites whose content LASER consumes.
\section{The LASER Framework}
\label{sec:framework}
\subsection{Threat Model and Design Requirements}
\label{sec:threat}
The modern utility enterprise spans IIoT endpoints, communication networks, operational platforms, control-center systems, and analytic services. AI enters as embedded edge models, as vendor-managed cloud services, and as generative or agentic assistants in human workflows, and each form imports dependencies on external datasets, models, registries, plug-ins, and orchestration code. Adversaries are grouped into three capability tiers following \cite{atlas_case,doe_report}, running from commodity actors using widely available malware, through organized groups that build custom tooling against supply chain intermediaries, to state-aligned actors combining zero-day discovery, supply chain implantation, and control-system tradecraft. The three tiers are represented across the threat-actor-activity ladder of Table~\ref{tab:anchors_top}, from commodity actors at the low levels to named state-aligned groups at the top, and the campaign exemplars cited throughout this work sit at that top tier, since public advisories place them there, including the safety-system malware of 2017 \cite{cisa_advisory_triton}, the software-build compromise of 2020 \cite{cisa_advisory_solarwinds}, the controller-targeting toolkit disclosed in 2022 \cite{cisa_advisory_pipedream}, and the infrastructure pre-positioning reported in 2024 \cite{cisa_volttyphoon}. Campaigns are identified by government advisories rather than vendor activity-group labels, since those labels differ across providers and cannot be verified independently.

Several attack surfaces distinguish IIoT supply-chain risk from its generic IT counterpart. Over-the-air firmware channels grant remote write access to long-lived field devices~\cite{nist_sp80082}. Edge AI accelerator firmware carries silicon-level opacity that utility procurement rarely penetrates~\cite{nist_sp800161,nist_ir8259}. Sensor and telemetry provenance, once compromised, may propagate into downstream models that consume the compromised inputs \cite{goldblum2022dataset,gu2019badnets}. Root-of-trust chains depend on vendor-managed key infrastructure, and device lifecycles of fifteen to twenty years~\cite{nist_sp80082} sit uneasily beside modern update cadences. These surfaces feed the scoring directly, since over-the-air and root-of-trust dependencies raise $D$, $O$, and $C$, while provenance compromise appears as propagation exposure $\kappa$.

\begin{figure*}[!htbp]
    \centering
    \includegraphics[
        width=\linewidth,
        trim={0 45pt 0 45pt},
        clip
    ]{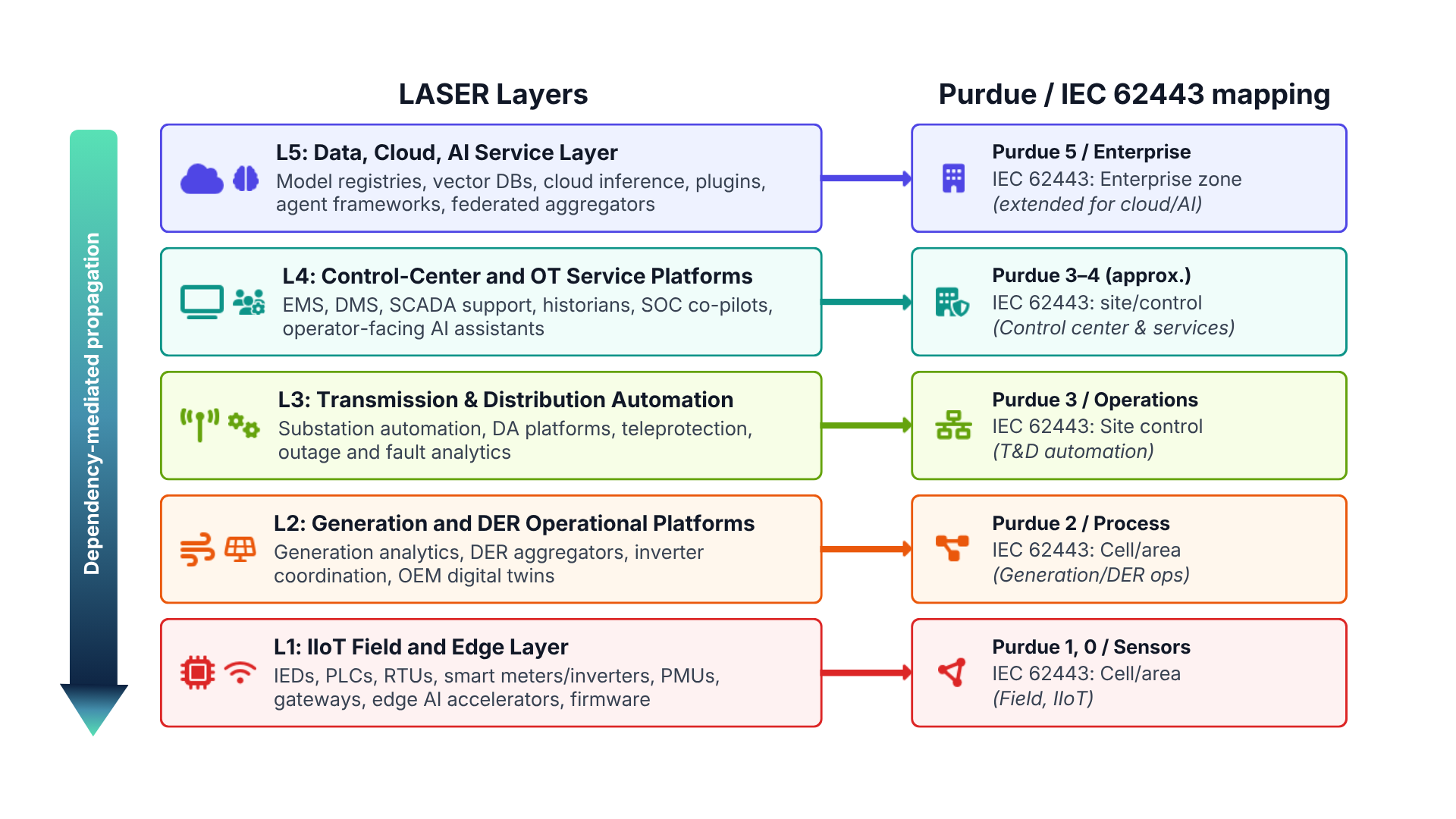}
    \caption{LASER five-layer architecture as a functional
    crosswalk to the Purdue model and IEC 62443 zones.}
    \label{fig:laser}
\end{figure*}
\subsection{Framework Definition}
LASER is defined as the tuple
\begin{equation}
\Lambda = (\mathbf{L}, \mathcal{D}, \mathcal{C}, \mathcal{M}, \Sigma)
\end{equation}
where $\mathbf{L} = \{L_1, \dots, L_5\}$ is the ordered layer set; $\mathcal{D}: \mathbf{L} \to 2^{\mathcal{V}}$ maps layers to externally sourced dependencies (hardware, firmware, software, data, models, APIs, cloud services, orchestration); $\mathcal{C}: \mathbf{L} \to 2^{\mathcal{O}}$ maps layers to control objectives; $\mathcal{M}: \mathcal{F} \to 2^{\mathbf{L}}$ maps external framework elements to layers; $\Sigma$ is the scoring function of Section~\ref{sec:scoring}. The unit of analysis is the asset or asset class. For an asset $a$ with layer assignment $L_p(a)$, the scoring function returns a score $P_a \ge 0$, so $\Sigma$ maps assessed assets, given their layer context, to scores rather than mapping a whole layer to a single number. The layers of $\mathbf{L}$ provide the contextual partition that fixes how an asset is scored and localizes the result, and the framework prioritizes assets within and across layers. Where a layer-level summary is required, we use the governance roll-up $\Gamma(L_j) = \big(\max_{a \in L_j} G_a,\; N_j\big)$, pairing the highest inherent exposure $G_a$ in the layer, which is the governing quantity defined in Section~\ref{sec:scoring}, with the count $N_j$ of its assets that trigger the broad override of Section~\ref{sec:veto}; a layer with no assessed asset has no roll-up. The roll-up summarizes exposure, the axis that governs assurance attention, rather than the recovery-adjusted score. This roll-up is a governance-escalation summary and not an estimate of aggregate layer risk, since a heterogeneous layer is not reducible to a single scalar. A parallel supplier roll-up $\Gamma_{\mathrm{sup}}(s) = \big(\max_{a \in \mathcal{A}(s)} G_a,\; |\mathcal{A}(s)|\big)$ groups the assets $\mathcal{A}(s)$ that share an external supplier $s$~\cite{iso27036} and pairs the highest inherent exposure among them with their count, so it surfaces the common-mode exposure a single shared vendor creates, such as the single gateway original-equipment manufacturer of Section~\ref{sec:cases} whose compromise would reach every asset built on it, which the per-asset scores do not express on their own. The layer set $\mathbf{L}$ is a parameter of the tuple rather than a fixed feature of the framework. Nothing in the scoring function of Section~\ref{sec:scoring} depends on $|\mathbf{L}| = 5$, and the properties of Section~\ref{sec:properties} hold for any finite partition, so a utility using a four-zone or seven-zone decomposition may instantiate the framework on it directly. The instantiation used throughout this work takes five layers because that is a practical partition separating field-resident execution, operational platforms, and cloud and AI services while remaining expressible in both the Purdue level structure and the IEC 62443 zone structure, and we make no claim that it is minimal or optimal. We note the one consequence of changing $|\mathbf{L}|$, which is that Proposition~\ref{prop:beta} bounds $\beta$ through the reachable range of $G$ and so is unaffected, while the elasticities $w_i/W$ of Proposition~\ref{prop:elast} depend on the dimension count and not on the layer count.
\begin{figure*}[!ht]
\centering
\includegraphics[width=\textwidth]{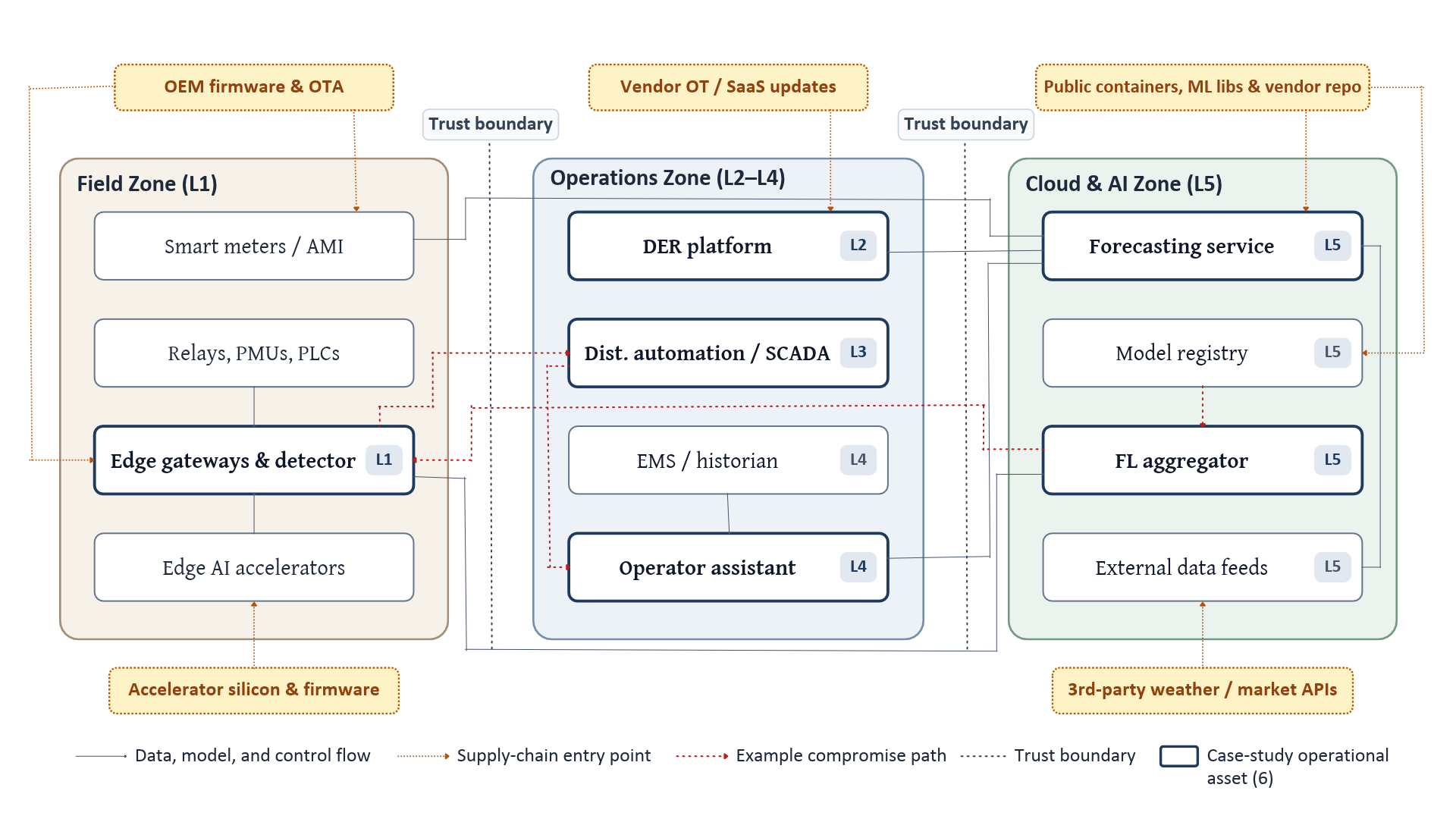}
\caption{IIoT-to-cloud dependency graph with supply-chain entry points, trust boundaries, and an example compromise path.\\[2pt] {\footnotesize Abbreviations: AMI, advanced metering infrastructure; PMU, phasor measurement unit; PLC, programmable logic controller; EMS, energy management system; OTA, over the air; SaaS, software as a service.}}
\label{fig:depgraph}
\end{figure*}

LASER's layers are a functional grouping for assurance prioritization, offered as an application-specific crosswalk to the Purdue model rather than a strict equivalence. LASER L1 aligns with Purdue Levels 0 and 1, L2 with Level 2, L3 with Level 3, and L4 with control-center and operational-service functions, which sit around Purdue Levels 3 to 4 depending on deployment, with the demilitarized zone near Level 3.5. L5 corresponds to the enterprise and cloud tier, extended with the cloud and AI services that the original architecture did not include. IEC 62443 zones are defined by security requirements rather than fixed hierarchy positions, so that mapping is by analogy, and the functional grouping is distinct from network placement and standards conformance.

\textbf{L1 (IIoT Field and Edge Layer)} holds the field devices and firmware of Fig.~\ref{fig:laser}, which have constrained compute, lifetimes of fifteen to twenty years~\cite{nist_sp80082}, and direct cyber-physical integration. The recurring concerns are firmware provenance, secure boot, hardware root of trust, and vendor-managed update channels \cite{nist_ir8259,iec62443}. Compromise at this layer can corrupt the sensing inputs of dependent consumers that lack an independent check \cite{yu2023cps,zhang2024vulnerability}.

\textbf{L2 (Generation and DER Operational Platforms)} covers generation plant software, DER aggregation, inverter orchestration, OEM analytics, and digital twins, where opaque OEM updates and hidden cloud dependencies inside nominally on-premises analytics dominate.

\textbf{L3 (Transmission and Distribution Automation)} covers substation and distribution automation, teleprotection support, and fault analytics, where the short pathway from analytics to reliability-critical functions amplifies even moderate compromises.

\textbf{L4 (Control-Center and OT Service Platforms)} is where aggregated IIoT data reaches operator workflows; vendor SaaS, remote support, and broad orchestration privileges dominate its concern list.

\textbf{L5 (Data, Cloud, and AI Service Layer)} hosts the cloud and AI services of Fig.~\ref{fig:laser}, whose documented risks include model tampering, poisoned training data, compromised registries, malicious plug-ins, and excessive agency \cite{owasp_llm,atlas_case,gu2019badnets,carlini2024webscale}. Federated learning aggregation and LLM orchestration typically reside here even when the participating endpoints sit at L1 \cite{nguyen2021flsurvey,fang2020fl}.

\textit{Layer assignment.} Each asset is described by its execution layer $\ell(a)$, whether its governance authority $g(a)$ governs operator workflows, a consequence/dependency layer $c(a)$, namely the layer where its principal operational consequence materializes or, for a field- or cloud-resident asset, the upper layer whose workflow it serves or on which it depends, and a cloud-service dependency indicator $q_5(a) \in \{0,1\}$ recording whether the asset consumes an $L_5$ service. LASER records a primary layer $L_p$ and, when applicable, a principal secondary layer $L_s$, which is initialized to $\varnothing$. The execution, principal-consequence, and dependency or served layers are kept as separate fields in the assessment record; the single input $c(a)$ that seeds $L_s$ is the principal coupling layer among these, taken as the principal operational consequence for an asset resident at an operational layer and as the governing dependency or served layer for a field- or cloud-resident asset whose consequence materializes elsewhere, with that choice recorded as a documented judgment rather than fixed by the algorithm. Four rules fix these layers. The IIoT-edge rule places at $L_1$ any component whose execution logic resides on a field device or edge gateway. The governance rule places at $L_4$ any component that directly governs operator workflows, even when it consumes $L_5$ services. The cloud rule places an $L_5$-resident asset at $L_5$ and records the operational layer it serves as secondary. The consequence fallback places any remaining asset where its principal consequence materializes. When several rules apply, the IIoT-edge and governance rules take precedence over the cloud and fallback rules, because field-resident execution introduces supply-chain surface, in firmware, hardware root of trust, and over-the-air updates, that an assessment confined to upper layers would miss. For instance, an edge AI accelerator issuing protective commands satisfies both the IIoT-edge and governance rules, so L1 takes precedence and, when its principal operational consequence is the operator-control workflow so that $c(a)=L4$, L4 is recorded as the principal secondary layer, with any further relations stored in the assessment record. Algorithm~\ref{alg:assign} standardizes layer assignment given the recorded inputs, while asset boundaries, execution location, governance authority, and principal consequences remain assessor judgments supported by evidence.

\begin{algorithm}[t]
\caption{Layer assignment for asset $a$.}
\label{alg:assign}
\footnotesize
\begin{algorithmic}[1]
\Require $\ell(a)$, $g(a)$, $c(a)$, $q_5(a)$ \Comment{execution, governance, dependency, $L_5$-service use}
\Ensure primary $L_p$; optional secondary $L_s$
\State $L_s \gets \varnothing$ \Comment{initialize secondary layer}
\If{$\ell(a)$ is a field device or edge gateway} \Comment{IIoT-edge rule}
  \State $L_p \gets L_1$; \ $L_s \gets c(a)$ if $c(a) \neq L_1$
\ElsIf{$g(a)$ governs operator workflows} \Comment{governance rule}
  \State $L_p \gets L_4$; \ $L_s \gets L_5$ if $q_5(a) = 1$
\ElsIf{$\ell(a) = L_5$} \Comment{cloud rule}
  \State $L_p \gets L_5$; \ $L_s \gets c(a)$ if $c(a) \neq L_5$
\Else \Comment{consequence fallback}
  \State $L_p \gets c(a)$; \ $L_s \gets \varnothing$
\EndIf
\State \Return $(L_p, L_s)$
\end{algorithmic}
\end{algorithm}

\section{Scoring Methodology}
\label{sec:scoring}
The score is intended as an anchored prioritization signal rather than a probability of compromise or an actuarial loss estimate. Three families of existing approaches fall short of the prioritization need. Ordinal heat-map matrices in NERC CIP-013 practice \cite{nerc_cip013} and the qualitative levels of NIST SP 800-161 \cite{nist_sp800161} treat exposure as a single scalar, so systems with very different supply-chain profiles can receive identical scores, and Cox \cite{cox2008} has shown that ordinal multiplication in risk matrices can produce rank reversals under monotone transformations of the inputs. Quantitative approaches such as FAIR \cite{fair_book}, CVSS v4 \cite{cvss4}, and NIST SP 800-30 \cite{nist_sp80030} provide loss-analysis, vulnerability-scoring, or risk-assessment structures, but they do not supply the layer-contextualized assurance-screening function proposed here, nor a first-class propagation-exposure dimension or a separated treatment of resilience. AI-specific efforts, including the OWASP guidance \cite{owasp_ai_exchange,owasp_llm}, MAESTRO \cite{maestro_full}, and ATLAS \cite{atlas_case}, are taxonomies rather than priority metrics.

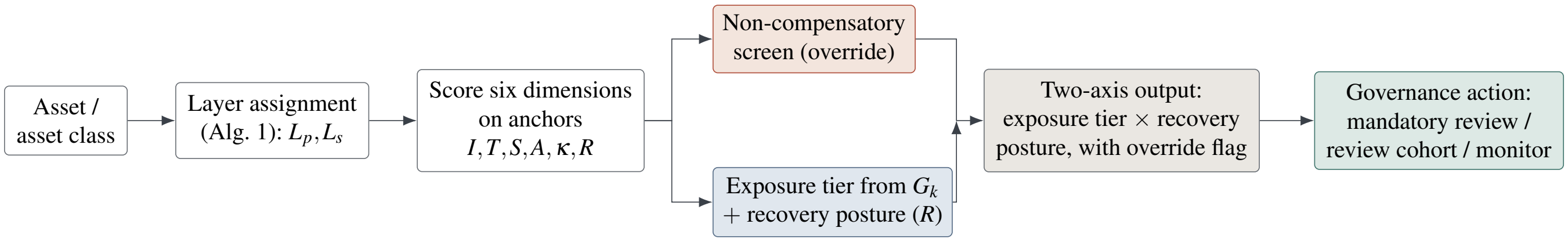
\begin{figure*}[htbp]
\centering
\resizebox{\textwidth}{!}{%
\begin{tikzpicture}[font=\small,>=latex,
  box/.style={draw=inkb!75,rounded corners=2pt,align=center,inner sep=5pt,minimum height=9mm,fill=white},
  sbox/.style={draw=inkb!75,rounded corners=2pt,align=center,inner sep=4pt,minimum height=8mm},
  >={Latex[length=2mm]}]
\definecolor{inkb}{RGB}{58,64,72}
\definecolor{scrfill}{RGB}{243,229,221}
\definecolor{scrln}{RGB}{176,78,58}
\definecolor{rankfill}{RGB}{224,231,238}
\definecolor{rankln}{RGB}{86,108,134}
\definecolor{outfill}{RGB}{234,231,226}
\definecolor{govfill}{RGB}{221,233,229}
\definecolor{govln}{RGB}{66,118,110}
\node[box] (a) at (0,0) {Asset /\\ asset class};
\node[box,right=7mm of a] (b) {Layer assignment\\ (Alg.~\ref{alg:assign}): $L_p,L_s$};
\node[box,right=7mm of b] (c) {Score six dimensions\\ on anchors\\ $I,T,S,A,\kappa,R$};
\node[sbox,fill=scrfill,draw=scrln,right=10mm of c,yshift=12mm] (s) {Non-compensatory\\ screen (override)};
\node[sbox,fill=rankfill,draw=rankln,right=10mm of c,yshift=-12mm] (r) {Exposure tier from $G_k$\\ $+$ recovery posture ($R$)};
\node[box,fill=outfill,right=10mm of s,yshift=-12mm] (o) {Two-axis output:\\ exposure tier $\times$ recovery\\ posture, with override flag};
\node[box,fill=govfill,draw=govln,right=8mm of o] (g) {Governance action:\\ mandatory review /\\ review cohort / monitor};
\draw[->,inkb] (a)--(b); \draw[->,inkb] (b)--(c);
\draw[->,inkb] (c.east) -- ++(4mm,0) |- (s.west);
\draw[->,inkb] (c.east) -- ++(4mm,0) |- (r.west);
\draw[->,inkb] (s.east) -| ($(o.west)+(-4mm,0)$) -- (o.west);
\draw[->,inkb] (r.east) -| ($(o.west)+(-4mm,0)$);
\draw[->,inkb] (o)--(g);
\end{tikzpicture}%
}
\caption{Overview of the LASER screening protocol, from asset to governance action.}
\label{fig:method}
\end{figure*}

\textit{Decision-theoretic foundation.} LASER is posed as a multi-criteria prioritization problem rather than as risk estimation, so its methodology is grounded in multi-attribute value theory and in the composite-indicator methodology, not in actuarial or probabilistic risk measurement \cite{keeney1976,keeney1992vft,belton2002mcda,oecd2008ci}. Each dimension is a constructed value function in the sense of Keeney \cite{keeney1992vft}, and the dimensions are combined by a weighted geometric aggregation, the form the composite-indicator literature selects when partial rather than full compensation among criteria is desired \cite{oecd2008ci,munda2008}. The framework is deliberately a two-stage decision model. The first stage is a non-compensatory screen, the override of Section~\ref{sec:veto}, which flags any asset whose single consequence-bearing dimension is catastrophic, in the manner of a disjunctive, non-compensatory threshold screen in decision analysis \cite{belton2002mcda}. The second stage is a compensatory ranking, the value aggregation of Section~\ref{sec:properties}, which orders assets by inherent exposure, and a screened asset keeps its tier while the override escalates it regardless. Recovery capability then enters as a bounded subordinate modifier that refines urgency within an exposure class without displacing it. This separation of a non-compensatory safeguard from a compensatory ranking, and of inherent exposure from recovery, is the core decision structure of the method, and the sections that follow develop each stage and its assumptions in turn. We present the screening protocol, its non-compensatory escalation, its evidence discipline, and its two-axis exposure and recovery output as the contribution, within which the geometric aggregate is one disclosed and bounded component that the same two-axis logic could in principle exchange for another compensatory form. Fig.~\ref{fig:method} summarizes the protocol as a whole.

\subsection{Scoring Dimensions}
\label{sec:dims}

Each assessed asset, localized to its assigned layer and indexed by $k$, is scored on five risk dimensions and one resilience dimension, all on a constructed $[1,5]$ scale whose levels are pinned to the substantive anchors of Table~\ref{tab:anchors_top}, so the values are treated as a constructed value scale rather than ordinal labels, as Section~\ref{sec:measurement} sets out. Level 1 always denotes the minimum operational presence of the quantity, and all five levels of every quantity are stated explicitly in Table~\ref{tab:anchors_top} rather than left to interpolation. The anchors are of three kinds, and the table marks which is which, since the distinction governs how far a score can be defended. Some, marked $\dagger$, reference an external register or standard, such as the SAIDI index of IEEE Std 1366 \cite{ieee1366}, the contingency concepts of NERC TPL-001 \cite{nerc_tpl001}, and entries in the CISA Known Exploited Vulnerabilities catalog \cite{cisa_kev} or Dragos activity-group reporting \cite{dragos_yir}. The screening bands expressed through these are locally selected and are not prescribed by the standards. Others, marked $\ddagger$, are counted from artifacts the assessor already holds, such as supplier counts and fan-out. The remainder are rubric judgments and require local calibration before use, with recalibration after any anchor-driving incident. The KEV-count bands in Table~\ref{tab:anchors_top} are indicative, keyed to catalog activity over a rolling eighteen-month window, and should be re-derived with explicit thresholds from current data at deployment. A KEV or CVE maps to an asset's exploitable-presence score when its CPE, or the vendor, product, and version in the asset's software bill of materials (SBOM), matches a component the asset declares; absent an SBOM the match is made on the primary firmware or software vendor and product and recorded as the evidence basis. The threat anchors are time-sensitive, so actor activity and exploitable presence are scored over a rolling eighteen-month operational lookback, while historical incidence uses a separately declared historical window, ordinarily five years, with older but highly comparable events recorded as contextual evidence, which keeps two assessors from reading the same evidence to different levels by choosing different horizons. When a bundled anchor's indicators fall in different levels, the assessor assigns the higher level and records the conflicting evidence, except for resilience, where the assessor instead assigns the highest level whose required recovery conditions are all supported and reports conflicting evidence separately, since taking the higher level there would overstate recovery. Each score carries an evidence class, public-advisory, architectural, or internal-procurement, and an assessor confidence. When a dimension cannot be evidenced, the assessor records it as unscored and routes the asset to evidence-gathering review, or, where a provisional score is needed, assigns the highest level consistent with the evidence and widens the ambiguity interval of Section~\ref{sec:allocation}, treating the tier as non-definitive.

\begin{table*}[htbp]
\centering
\caption{Scoring anchors for the ten scored quantities, with all five levels stated. $\dagger$ marks anchors from an external register or standard, $\ddagger$ anchors counted from held artifacts; unmarked rows need local calibration. MTTR denotes mean time to recovery and BOM a bill of materials; for $D_k$, when supplier breadth and BOM completeness fall in different bands, the higher (more severe) band is taken.}
\label{tab:anchors_top}
\footnotesize
\setlength{\tabcolsep}{3.5pt}
\renewcommand{\arraystretch}{1.18}
\resizebox{\textwidth}{!}{%
\begin{tabular}{@{}>{\raggedright\arraybackslash}p{2.1cm} c >{\raggedright\arraybackslash}p{2.5cm}>{\raggedright\arraybackslash}p{2.5cm}>{\raggedright\arraybackslash}p{2.5cm}>{\raggedright\arraybackslash}p{2.5cm}>{\raggedright\arraybackslash}p{2.5cm}@{}}
\toprule
\headrow
\hdr{Dimension} & \hdr{Sym.} & \hdr{Level 1} & \hdr{Level 2} & \hdr{Level 3} & \hdr{Level 4} & \hdr{Level 5} \\
\midrule
Operational impact & $I_k\,\dagger$ & Cosmetic; no reliability effect; SAIDI ${<}0.05$ & Minor localized; recovered in hours; SAIDI $0.05$--$0.5$ & Localized N-1 warning; SAIDI 0.5--5 min/cust-yr & Regional, nearing N-1-1; sustained zonal shed; SAIDI $5$--$30$ & Loss of N-1-1; uncontrolled shed; cascading; SAIDI ${>}30$ or bulk instability \\
\addlinespace
\rowcolor{zebra}
Threat actor activity & $\mathrm{TAA}_k\,\dagger$ & No credible targeting reported & Commodity actors seen & Organized actors vs comparable classes & Organized actors targeting this class & Named state-aligned groups active \\
Exploitable vulns & $\mathrm{EVP}_k\,\dagger$ & No KEV entries (0) & Isolated KEV/CVE, patched (1--2 patched) & Some KEV or unpatched high-sev CVEs (1--2 unpatched) & Several KEV, some unpatched (3--5) & Numerous KEV; recent critical CVEs (${>}5$) \\
\rowcolor{zebra}
Historical incidence & $\mathrm{HAI}_k\,\dagger$ & None for this class & Isolated, loosely comparable & Documented, comparable systems & Several documented, comparable & Repeated, near-identical assets \\
\addlinespace
Dependency complexity & $D_k\,\ddagger$ & $\le 2$ suppliers; full BOM & 3--9; BOM mostly complete & 10--25; BOM partial & 26--50; BOM largely absent & $>50$; no adequate component inventory \\
\rowcolor{zebra}
Opacity & $O_k$ & Provenance verifiable & Mostly attestable, some gaps & Mixed; some components attestable & Largely black-box & Black-box service; no provenance \\
Concentration & $C_k\,\ddagger$ & Diversified; largest $\le 25\%$ & Largest $26$--$40\%$ & One supplier $41$--$60\%$ & One $61$--$75\%$; hard to substitute & One $>75\%$; substitution infeasible \\
\addlinespace
\rowcolor{zebra}
Autonomy & $A_k$ & Sensor/display; no automated decision & Advisory; human approves each action & Shapes decisions; human authorization precedes execution & Executes within a predetermined, constrained scope; supervises exceptions & Broad or insufficiently bounded authority; no prior authorization or effective constraint (e.g.\ agentic AI) \\
Propagation exposure & $\kappa_k\,\ddagger$ & Fan-out $\le 1$; contained & $2$--$5$; locally contained & $6$--$20$; single utility & $21$--$100$; multi-territory & $>100$; interconnect/sector \\
\addlinespace
Resilience & $R_k$ & No tested fallback; MTTR $>$ week & Fallback rarely exercised; MTTR days & Fallback exercised occasionally; MTTR $\le$ day & Periodic failover tests; MTTR hours & Hot standby, scheduled tests; MTTR minutes \\
\bottomrule
\end{tabular}%
}
\end{table*}

\textit{Operational Impact} $I_k$ measures the consequence to grid reliability, safety, or cyber response should the asset be compromised. The three consequence types are not naturally one scalar, so each of the reliability, safety, and response-burden consequences is mapped to the five-level severity scale and the asset takes the highest level across the three, recording the basis, as with the other bundled anchors above. Table~\ref{tab:anchors_top} states the reliability calibration in full; its levels combine a steady-state interruption measure (SAIDI) with contingency-state references (N-1, N-1-1), and an asset is placed at the highest reliability level any of its worst-case consequences matches. Safety and response consequences are placed at the level of matching severity, which typically places a safety consequence at the higher levels; this is a maximum across severity-mapped consequence types rather than a lexicographic safety-first rule. The safety and response-burden severity assignments are not separately anchored in Table~\ref{tab:anchors_top} and require a locally documented severity rubric before use.

\textit{Threat Pressure} $T_k$ separates three epistemically distinct questions that a single threat rating conflates, namely who is currently active against this class of asset, what is presently exploitable in it, and what has actually happened to comparable systems. Writing $\mathrm{TAA}_k$, $\mathrm{EVP}_k$, and $\mathrm{HAI}_k$ for the three,
\begin{equation}
\label{eq:t}
T_k = \frac{w_{\mathrm{TAA}} \mathrm{TAA}_k + w_{\mathrm{EVP}} \mathrm{EVP}_k + w_{\mathrm{HAI}} \mathrm{HAI}_k}{w_{\mathrm{TAA}} + w_{\mathrm{EVP}} + w_{\mathrm{HAI}}}
\end{equation}
with positive sub-weights and $T_k \in [1,5]$. Separating them matters operationally, since an asset scoring high on actor activity but low on exploitable presence calls for monitoring, whereas the reverse calls for patching.

\textit{Supply-Chain Exposure} $S_k$ decomposes exposure into dependency complexity $D_k$, opacity $O_k$, and concentration $C_k$, the latter read as the share of an asset's critical dependencies met by its single largest supplier, combined as $S_k = (w_D D_k + w_O O_k + w_C C_k)/(w_D + w_O + w_C)$ with nonnegative sub-weights and $w_D + w_O + w_C > 0$, since breadth of supply, inability to inspect it, and reliance on a single provider suggest different remedies. Both $T_k$ and $S_k$ arithmetic-average their sub-components, in contrast to the geometric aggregation across the top-level dimensions, so they are interpretable compensatory summaries in which a low facet can offset a high one; assessors therefore consult the retained sub-components, not the mean alone, when selecting controls. Equal sub-weights are the default in every reported score, and the sub-weight sensitivity of Section~\ref{sec:stability} bounds the influence of that choice. Dependency complexity reads supplier and dependency breadth together with inventory completeness, so it can overlap with opacity when an inventory is incomplete, and we retain the two as separate facets rather than claim they are independent.

\textit{Autonomy and Decision Agency} $A_k$ is defined on the counterfactual in which the asset's supply chain is compromised, so it measures the consequence amplification following from the decision authority the component holds rather than what it does in benign operation, which is what makes the dimension monotone. The scale attaches to decision authority and not to implementation technology, so AI inference, learned models, and rule-based logic are treated alike, with a passive PMU scoring 1, an operator-mediated SCADA platform 2 or 3, an automated relay protection scheme 4, and an agentic deployment 4 or 5 according to whether its authority is bounded and independently constrained rather than by its being agentic. Keying the dimension to the mere presence of AI would instead leave high-authority conventional controls such as automated protection schemes unscored, which the authority-based definition avoids by scoring them on the same dimension. The dimension distinguishes authority to execute an action from authority to shape a human decision, since these are different mechanisms. Where a component only informs or ranks, with a human who decides and can override, it sits at level~2 or~3 by the anchor, at level~2 when the human forms the decision independently and the component only supplies information, and at level~3 when the component materially shapes the decision the human then authorizes; it is read at level~4 only when the human oversight is argued to be ineffective in the relevant setting, as with pro-forma approval under time pressure, which is an assumption about operating conditions the assessor must record and which the case study of Section~\ref{sec:cases} carries as a disputed reading rather than a default. Downstream actuation authority is counted only when a compromised output can cause that actuation without an effective independent validation barrier, and this effective-authority rule is applied uniformly across the case-study assets.

\textit{Propagation Exposure} $\kappa_k$ is a static fan-out proxy for the number of downstream assets or workflows that consume an asset's outputs and would act on them without independent corroboration, and it is not a model of electrical cascade propagation. The fan-out thresholds of Table~\ref{tab:anchors_top} are approximately logarithmically spaced, representing order-of-magnitude changes in reach rather than an exact affine mapping, and the corroboration judgment requires local calibration. The fan-out count and the geographic descriptor at each level are alternative escalation indicators under the highest-applicable-level rule, so either can set the level and both need not hold, as with a thirty-consumer asset placed at level~4 on its count. Either an asset inventory or a data-flow diagram suffices, so no dependency graph is presupposed, and $\kappa_k$ retains the thinnest external anchoring of the five, so an organization treating it as less reliable may reduce $w_\kappa$ with the consequence made explicit by Proposition~\ref{prop:elast}, and reducing $w_\kappa$ to $0.5$ with the other weights at $1$ leaves the operator assistant Critical at $G = 4.39$, so the headline assignment is robust to this reduction in the propagation weight. Propagation is represented separately from consequence at the originating asset \cite{fair_book,nist_sp80030}; the limitations of the static proxy, and a topology-aware alternative, are discussed in Section~\ref{sec:discussion}.

\textit{Separation of the consequence-bearing dimensions.} Operational impact, autonomy, and propagation exposure capture three distinct considerations, namely harm at the asset, authority exercised after compromise, and downstream reach, and they motivate different controls \cite{keeney1992vft}. LASER models the trade-off between any two as not depending on the level of the third, the separability assumption the multiplicative form of Section~\ref{sec:properties} rests on. The three are correlated in practice, which is a statistical dependence and not a preferential one, so it does not violate separability, though the product can weight a shared consequence pathway more than once, an effect the ablation of Section~\ref{sec:stability} probes through alternative consequence architectures rather than isolates, and the override of Section~\ref{sec:veto} does not rely on.

\textit{Resilience} $R_k$ measures recovery capability through mean time to recovery (MTTR), tested fallback, redundancy, and manual override, and enters as a multiplicative discount rather than a risk-generating term, consistent with the NERC treatment of resilience as a recovery property \cite{nerc_cip013}. By default $R$ scores availability-recovery posture, with tested fallback read as evidence of availability recovery; crediting recovery against a specific compromise type, such as integrity recovery from a poisoned model, requires separately exercised evidence and is left as an extension of Section~\ref{sec:discussion}.

\subsection{Measurement Scale}
\label{sec:measurement}
The aggregation in Eq.~\ref{eq:wgm} multiplies the dimension values and interprets proportional changes, so the $[1,5]$ scale has to carry more than ordinal information. We therefore treat each dimension as a constructed value function in the sense of multi-attribute value theory \cite{keeney1992vft,belton2002mcda}, mapping anchored consequence levels to a common bounded value range rather than carrying ordinal labels. Every level in Table~\ref{tab:anchors_top} is pinned to a substantive referent, and the interior spacing encodes the relative value increment between adjacent anchors, which is a normative modeling judgment rather than a measured physical quantity. Operational impact is anchored to SAIDI bands, propagation exposure to fan-out on a logarithmic scale, exploitable presence and historical incidence to counts in public catalogs, dependency complexity and concentration to supplier counts, and autonomy to a defined ladder of decision authority. This is value-scale construction as practiced for composite indicators and for value functions in decision analysis \cite{oecd2008ci,keeney1976}, and it is the level of measurement the weighted geometric aggregation of Section~\ref{sec:properties} presumes.

The positive floor and interior spacing are explicit value-model parameters rather than physical measurements. We distinguish three senses of scale invariance. Rescaling one dimension by a factor $c$ changes the numerical score, since $G' = c^{w_i/W} G$, so the aggregate is not numerically invariant; a common rescaling applied to every asset leaves the ranking unchanged, and tiers are unchanged only if the band thresholds are transformed consistently. The aggregate is not invariant to additive relocation of the encoded scale, and because it is additive in the logarithms of the values the commitment is that each log-value is interval-scaled with the floor fixing the origin, so the floor of~1 is a positive value-scale floor that keeps the aggregate positive rather than an empirical zero or a claim that every dimension carries nonzero operational exposure, which is what gives the aggregation its partial-compensation rather than veto behavior. Section~\ref{sec:stability} tests bounded anchor recalibration and floor relocation, the latter moving the exposure tier for 20 to 28 percent of the input-space profiles depending on the floor value while the Critical share stays near 2 percent, with opacity and the corroboration judgment inside propagation exposure the least externally grounded elements. The present work does not empirically establish the value increments between adjacent anchors, so scores near a boundary are reported as indeterminate rather than as precise ranks.

\subsection{LASER Priority Score}

The LASER Priority Score of asset $k$, localized to its assigned layer, is defined as
\begin{equation}
\label{eq:wgm}
P_k = \left( I_k^{w_I} \cdot T_k^{w_T} \cdot S_k^{w_S} \cdot A_k^{w_A} \cdot \kappa_k^{w_\kappa} \right)^{1/W} \cdot \delta(R_k)
\end{equation}
where $W = w_I + w_T + w_S + w_A + w_\kappa$, all weights are non-negative with $W > 0$, the score is computed for an asset or asset class and localized to its layer rather than reducing a layer to one number, and the resilience discount is
\begin{equation}
\label{eq:resilience}
\delta(R_k) = 1 - \beta \cdot \frac{R_k - 1}{4}, \quad \beta \in [0, 1]
\end{equation}
We use $\beta = 0.2$, the largest value for which the recovery credit cannot exceed one score unit, by Proposition~\ref{prop:beta}. At $R_k = 1$ (no recovery capability), $\delta = 1.0$ (no discount). At $R_k = 5$ (continuous redundancy with tested fallback), $\delta = 1 - \beta = 0.8$ (20\% discount). With equal weights across the five risk dimensions and $\beta = 0.2$, Eq.~\ref{eq:wgm} reduces to
\begin{equation}
\label{eq:gm}
P_k = \big( I_k \cdot T_k \cdot S_k \cdot A_k \cdot \kappa_k \big)^{1/5} \cdot \left( 1 - 0.2 \cdot \frac{R_k - 1}{4} \right)
\end{equation}

Writing $G_k$ for the pre-resilience weighted geometric aggregate, we have $P_k = G_k\,\delta(R_k)$. We name $G_k$ the inherent assurance exposure and $P_k$ the recovery-adjusted assurance priority, and we read $P_k$ as a recovery-adjusted priority rather than as residual risk, since the discount represents faster recovery and not a reduction in threat activity, supplier concentration, or decision authority. Because the discount shrinks as recovery capability rises, a higher $P_k$ within a tier reflects greater inherent exposure, weaker recovery posture, or both, so it marks the asset prioritized for recovery-improvement attention rather than one that recovers quickly. Results tables report $G_k$ and $P_k$ separately so that recovery is visible as a modifier rather than as a change in the underlying exposure.

The two quantities define a two-axis reading of the result. The band of the inherent aggregate $G_k$ is the exposure tier, and it is this tier, together with the override of Section~\ref{sec:veto}, that sets the level of assurance attention an asset receives. The recovery-adjusted priority $P_k$ then gives an exposure-weighted ordering of assets for recovery-improvement review within that attention level, and it is not read as moving an asset to a lower exposure tier, so a strong recovery posture refines the ordering of recovery-improvement work rather than reducing the inherent exposure. Where the two bands differ, which Section~\ref{sec:stability} finds for $27.8\%$ of the input-space profiles, the higher exposure tier governs the attention the asset receives.

Recovery is also reported as an ordinal posture, weak for $R \le 2$, moderate for $R = 3$, and strong for $R \ge 4$, so the governance reading of an asset is the pair of its exposure tier and its recovery posture together with any override flag. That pair is the two-dimensional output a practitioner acts on, and the scalar $P_k$ summarizes it only for ordering within a tier.

\subsection{Non-Compensatory Override}\label{sec:veto}
The weighted geometric mean is compensatory, so a severe value on one consequence-bearing dimension can be diluted by lower values on the others, leaving the aggregate moderate. For most prioritization this partial compensation is desirable, since the aggregate allows trade-offs among dimensions, but for safety-critical infrastructure a single dangerous dimension should not be masked in this way. We therefore attach a non-compensatory override that runs beside the score and leaves $P_k$ unchanged. This asset-level, consequence-triggered override is complementary to vulnerability-level decision schemes such as the stakeholder-specific vulnerability categorization (SSVC)~\cite{ssvc}, which routes an individual vulnerability through a remediation decision tree; LASER instead escalates an asset whenever a single consequence-bearing dimension is severe, independent of any one vulnerability. The broad rule used in the reported tables triggers mandatory review, independent of the computed tier, whenever operational impact, propagation exposure, or autonomy reaches level~5. It is a safety-screening rule representing a governance escalation rather than a calibrated estimate of compromise likelihood or loss, and an override flag cannot be removed by resilience credit, so a level-5 impact, propagation-exposure, or autonomy condition remains subject to mandatory review whatever value $P_k$ takes. The aggregate prioritizes the assets whose exposure is balanced across dimensions, while the override is the safety backstop for an asset that a single severe consequence dimension would otherwise leave mid-tier.

The broad rule has two limitations that an adopting organization should weigh. Under it, a level-5 autonomy value triggers review on its own even when operational impact is low, while a level-5 threat-pressure, opacity, or concentration value does not trigger review at all, despite the supply-chain emphasis of the framework. We therefore treat the override as policy-configurable and give the illustrative decision table of Table~\ref{tab:override}, which types each escalation to the review it should prompt rather than collapsing every trigger into one flag. Every row states a condition and the review action it warrants, so an organization can enable, disable, or retune rows under its own safety governance without altering the score. The broad rule is the baseline applied in every result reported here, and the typed table is offered as a recommended configurable policy rather than as the rule under which the present figures are computed. The table also restores a supply-chain trigger through its opacity and concentration row and a vulnerability trigger through its exploitable-presence row, both of which the broad rule omits.

\begin{table*}[htbp]
\centering
\footnotesize
\setlength{\tabcolsep}{6pt}
\renewcommand{\arraystretch}{1.2}
\caption{Illustrative configurable override policy and the review each condition prompts.}
\label{tab:override}
\begin{tabular}{l l}
\toprule
\headrow
\hdr{Condition} & \hdr{Recommended review action} \\
\midrule
$I_k = 5$ & Mandatory safety review \\
\rowcolor{zebra} $\kappa_k = 5$ and $I_k \ge 4$ & Systemic-propagation review \\
$A_k = 5$ and $I_k \ge 4$ & Autonomous-control review \\
\rowcolor{zebra} $O_k = 5$ or $C_k = 5$ & Supply-chain assurance review \\
$\mathrm{EVP}_k = 5$ and $\mathrm{TAA}_k \ge 4$ & Vulnerability-remediation review \\
\bottomrule
\end{tabular}%

\end{table*}

The typing narrows escalation as well as directing it, since over the full input space of Section~\ref{sec:stability} the broad rule escalates $48.8\%$ of profiles while the three consequence-typed rows escalate $27.2\%$, and the opacity, concentration, and exploitable-presence rows add supply-chain and vulnerability reviews the broad rule omits. Cross-tabulated against the exposure tier, the broad rule fires on $98.3\%$ of Critical, $73.6\%$ of High, $39.4\%$ of Medium, and $8.9\%$ of Low profiles, so most of its load falls on sub-Critical profiles where the compensatory aggregate alone would not escalate. Both behaviors stem from the concavity of the geometric mean: relative to an arithmetic mean it penalizes dispersion downward, as Section~\ref{sec:properties} notes, which is precisely why a single level-5 dimension paired with lower scores can be pulled below the Critical threshold and so requires the non-compensatory override. On the six operational case-study assets the two rules coincide, so their override column in Table~\ref{tab:cases} is unchanged, while the data-feed dependency of Section~\ref{sec:cases} is the exception, where the opacity row escalates an asset the broad rule and the aggregate tier both pass over. Organizations seeking a more conservative screen may add a compound rule that flags any asset with two or more of the five risk dimensions at level~4 or above, since the geometric mean assigns fewer profiles to the top tier under the specified input-space enumeration; it is offered as a configurable option without theoretical derivation. Reporting the override beside the tier, rather than folding it into the score, keeps the compensatory ranking and the single-dimension safeguard separately legible.

When an asset satisfies more than one row, the triggered review types are reported cumulatively. The consequence-typed rows read the top-level dimensions $I$, $\kappa$, and $A$ the results tables report, so those triggers are auditable from the reported scores, whereas the opacity, concentration, and exploitable-presence rows read sub-components a deployment records for audit, and these separate supply-chain conditions prevent a severe single deficiency from being obscured by the within-construct average. The six operational assets exercise only the consequence-typed rows, so their override flags are reproducible from Table~\ref{tab:cases}, while the data-feed dependency exercises the opacity row, as Section~\ref{sec:cases} shows.

\subsection{Properties of the Aggregation}
\label{sec:properties}

LASER adopts a weighted geometric aggregate as a normative partial-compensation rule, justified on decision-theoretic rather than numerical grounds. The rule assumes that the decision maker accepts a constant-elasticity trade-off structure among the encoded dimensions and that the relative trade-off between any two of them is not conditioned on the levels of the others. These are modeling assumptions rather than empirically elicited utility preferences, so the aggregate is used as an assumption-explicit composite-value construction and not as a uniquely derived utility function. The form imposes a separable constant-elasticity trade-off structure, since for the adopted aggregate the local derivative ratio between any two dimensions with strictly positive weights, $(\partial G/\partial x_i)/(\partial G/\partial x_j) = w_i x_j /(w_j x_i)$, depends only on those two encoded values and their weights and not on the levels of the others. This is a property of the specified functional form and not an empirical finding about the preferences of utility decision makers \cite{keeney1976,belton2002mcda}, and whether a particular utility's preferences actually have this constant-elasticity structure is a question we do not settle, since we elicit no preferences, and its examination is future work. The form is additive in the logarithms of the dimension values, as $\ln G = \tfrac{1}{W}\sum_i w_i \ln x_i$, so the measurement commitment is precisely that each $\ln x_i$ is interval-scaled with the chosen anchor spacing, which is the log-interval reading of the constructed value encoding of Section~\ref{sec:measurement}. The composite-indicator literature adopts this geometric form when partial rather than full compensation among criteria is wanted, since it penalizes imbalance that an arithmetic mean would average away \cite{oecd2008ci,munda2008}. Separability is a statement about preferences, not data, so it is consistent with the dimensions being statistically correlated in practice. Under the additional regularity and invariance conditions of Acz\'el and Saaty \cite{aczel1983}, the weighted geometric mean is the separable aggregation rule whose structure commutes with independent multiplicative rescaling of each dimension's units, meaning such a rescaling is absorbed into a multiplicative factor rather than changing the form, which corroborates the choice from a measurement-scale rather than a statistical direction; it is a statement about the functional form, not numerical invariance of the score.

Since $G(c,\dots,c) = c$ for any $c$ and any weights, an asset scoring $c$ on every risk dimension with $R_k = 1$ receives $P_k = c$ exactly. The boundaries at 2.0, 3.0, and 4.0 are therefore the images of the uniform anchor profiles at levels 2, 3, and 4, where the reference value 4.0 is the pre-resilience aggregate of a uniform Level-4 profile with no resilience credit. A Critical exposure tier requires $G_k \ge 4$, and this is the reading that governs assurance attention. If the recovery-adjusted score is also reported in bands, a Critical recovery-adjusted band requires $P_k \ge 4$, equivalently $G_k \ge 4/\delta(R_k)$, which is descriptive of recovery-adjusted urgency rather than governing. Recovery capability does not alter the underlying reference profile, but it raises the pre-resilience aggregate required to reach the recovery-adjusted Critical band. The bands thus inherit their meaning from the anchors, which provides an interpretable reference rather than empirical calibration against operational decisions. Second, $G$ is concave, so among profiles sharing a weighted mean the uniform profile is the unique maximizer for strictly positive weights, a zero-weighted dimension not entering the aggregate; under equal weights this strengthens to Schur-concavity, and a more dispersed profile of the same arithmetic mean scores lower. At a fixed arithmetic mean of 3.00 the profiles $(3,3,3,3,3)$, $(1,3,3,3,5)$, and $(1,1,3,5,5)$ score 3.00, 2.67, and 2.37 respectively.

\begin{propbox}
\begin{Proposition}[Constant elasticity]
\label{prop:elast}
$\partial \ln P_k / \partial \ln x_i = w_i / W$ for every risk dimension $x_i$ with positive weight and $P_k > 0$, independent of the operating point, where $P_k > 0$ holds under the positive floor and $\beta < 1$.
\end{Proposition}
\end{propbox}

Proposition~\ref{prop:elast} is what makes the weights interpretable. The normalized weight $w_i/W$ is the elasticity of the recovery-adjusted score with respect to a proportional change in $x_i$, holding the other risk dimensions and resilience fixed, so it can be elicited as an answer to a question an analyst can hold in mind. Constant elasticity also yields the one-factor range in closed form. Holding all other risk dimensions and resilience fixed, sweeping $x_i$ across the entire encoded range from level 1 to level 5 multiplies $P_k$ by $5^{w_i/W}$, so with equal weights the range is
\begin{equation}
\label{eq:range}
\Delta P_i \;=\; \Big( \prod_{j \ne i} x_j \Big)^{1/5} \big( 5^{1/5} - 1 \big)\, \delta(R_k)
\end{equation}
in which the factor $5^{1/5} - 1 \approx 0.3797$ is constant across dimensions and layers. The range therefore depends on the product of the other four encoded dimensions raised to the one-fifth power and on the recovery modifier, which is why no dimension dominates the sensitivity for balanced profiles. This is a one-factor finite-range result, not a local derivative, and it does not capture joint input changes, so a global variance-based analysis remains future work.

\begin{propbox}
\begin{Proposition}[Admissible resilience discount]
\label{prop:beta}
Let the discount be affine in $R_k$ with $\delta(1) = 1$ and $\delta(5) = 1 - \beta$. Then $\delta(R_k) = 1 - \beta (R_k - 1)/4$ uniquely. The recovery credit $G - P = \beta G (R_k - 1)/4$ is at most $\beta G \le 5\beta$ over $G \in [1,5]$, so requiring the credit to be at most one score unit is equivalent to $\beta \le 1/5$. This bounds the numerical credit, not categorical tier displacement, since with unit-width bands a credit of one score unit moves the recovery-adjusted band at most one tier below the exposure band, and that one-tier property in fact holds for all $\beta \le 1/4$ (the binding case being a Critical profile at $G = 4$, which stays at least High when $4(1-\beta) \ge 3$), so $\beta = 1/5$ is the stricter, score-unit choice. The bound constrains downward displacement only and does not preserve the ordering of $P_k$ across assets.
\end{Proposition}
\end{propbox}

Proposition~\ref{prop:beta} specifies the discount form and its maximum credit. The functional form is forced once the discount is affine on an equally spaced scale with the two boundary conditions. The value is bounded by the subordination principle of the two-axis reading of Section~\ref{sec:allocation}, under which exposure sets the governing tier and recovery only refines urgency within it. Keeping the maximum recovery credit $\beta G$ to at most one score unit holds the recovery-adjusted band within one tier of the exposure band for every profile, so recovery cannot lower the recovery-adjusted score by more than one score unit relative to inherent exposure. This bound does not preserve the ordering of $G_k$ across assets, since a strongly recovering high-exposure asset can take a lower $P_k$ than a weakly recovering lower-exposure one, which is precisely why LASER uses $G_k$, not $P_k$, to define the governing exposure tier. The bound is worst-case over the admissible range, since $G = 5$ requires every positively weighted dimension to equal 5, which under the default equal weights means all five dimensions at 5, a profile no case-study or retrospective asset approaches. We retain the profile-independent $\beta = 1/5$ as the default; a utility may adopt a value up to $1/4$, which keeps the one-tier displacement property while allowing a numerical credit above one score unit, or a larger value still, where values above $1/4$ permit displacement by more than one tier and the maximum displacement grows with the discount.

Under the adopted positive-floor encoding and default parameterization, the score is bounded in $[1-\beta, 5]$, which is $[0.8, 5]$. And resilience enters outside the root, so its influence does not dilute as risk dimensions are added, whereas each $w_i/W$ does; this is deliberate, since resilience describes the assessed asset's recovery capability rather than a source of inherent exposure. The bound $\beta \le 1/5$ depends only on the reachable range $G \le 5$, which a normalized geometric mean of inputs in $[1,5]$ preserves under any dimension count, so it is unchanged if the dimension set is extended.

\textit{Comparison with an additive baseline.} We also compare against an additive baseline $P^{\text{add}}_k = \delta(R_k)\sum_i w_i x_{k,i}/W$, which relates to Eq.~\ref{eq:gm} pointwise, since the arithmetic-geometric mean inequality gives $P^{\text{add}}_k - P_k = \delta(R_k)(A(\mathbf{x}_k) - G(\mathbf{x}_k)) \ge 0$ for every fixed profile, with equality only on uniform profiles for strictly positive weights, so at a fixed mean the gap grows with dispersion under a mean-preserving spread. The two forms agree on balanced profiles and separate only under dispersion, so the geometric mean matters where a single low dimension would otherwise be averaged away, while the complementary case of a single very high dimension is handled by the override of Section~\ref{sec:veto}. They separate at dispersion levels such as $(1,5,5,5,5)$, which scores 3.62 in the High band under Eq.~\ref{eq:gm} against 4.20 and Critical under the additive form, and over the full input space of Section~\ref{sec:stability} the two assign different bands for about a fifth of profiles. Top-level weight choice leaves the two Critical case-study assets Critical on the governing exposure tier under both an autonomy-heavy set $(0.5,1,1,2,1)$, where the FL aggregator rises to $G = 4.47$ and overtakes the operator assistant at $4.31$, which supports reporting the two as tied rather than ranked, and a safety-heavy set $(1.5,1,1,0.5,1.5)$, where the FL aggregator's exposure stays Critical at $G = 4.20$ while its recovery-adjusted $P_k$ is $3.99$, whereas a sub-weight sweep can move a near-boundary score across a band edge, so scores near a boundary are reported with the sub-weights used.

\textit{Weight-space and encoding robustness.} Sampling the five top-level weights from a Dirichlet$(1,\dots,1)$ distribution over $10^4$ draws characterizes the tier membership of each of the six case-study assets of Section~\ref{sec:cases} under weight uncertainty, and recalibrating the interior anchors within $\pm 0.4$ gives each asset's attainable exposure-tier interval. The two Critical assets stay Critical across every weight draw, the three other High-tier assets occupy a High--Critical interval, and the DER platform occupies a Medium--High interval, so an interval rather than a point tier is reported for the near-boundary cases, and the recovery-adjusted resolution $\Delta P_k$ stays below one score unit for all six. None of these six profiles has a level-1 input, so the scale floor does not bind here; its influence, dominant for profiles with level-1 inputs such as Triton's $\mathrm{HAI}=1$ and across the full input space, is the $20.0\%$ and $28.4\%$ floor-relocation effect reported below.

\textit{Topology-aware propagation.} Replacing the static fan-out count with a graph-centrality measure, out-degree or PageRank on the asset dependency relations of Fig.~\ref{fig:depgraph}, leaves the Critical cohort unchanged, since the operator assistant and the FL aggregator remain the two highest-reach assets; static fan-out is retained as the default because a complete dependency graph is often unavailable at screening time.

\begin{table*}[htbp]
\centering\footnotesize
\setlength{\tabcolsep}{5pt}\renewcommand{\arraystretch}{1.2}
\caption{Robustness of the case-study exposure tier to weight and encoding uncertainty.}
\label{tab:robust}
\begin{tabular}{l c c c c l}
\toprule
\headrow
\hdr{Asset} & \hdr{$P(\mathrm{Crit})$} & \hdr{$P(\mathrm{High})$} & \hdr{$P(\mathrm{Med})$} & \hdr{$\Delta P_k$} & \hdr{Tier interval} \\
\midrule
Operator assistant & 100\% & 0\% & 0\% & 0.24 & Critical \\
FL aggregator & 100\% & 0\% & 0\% & 0.23 & Critical \\
Forecasting service & 5\% & 95\% & 0\% & 0.25 & High--Critical \\
Dist.\ automation & 0\% & 100\% & 0\% & 0.19 & High--Critical \\
Edge detector & 18\% & 82\% & 0\% & 0.26 & High--Critical \\
DER platform & 0\% & 100\% & 0\% & 0.21 & Medium--High \\
\bottomrule
\end{tabular}
\end{table*}

\subsection{Stability and Uncertainty Analyses}\label{sec:stability}
Several analyses probe how far the reported tiers depend on the exact inputs. Two run on the illustrative profiles of Section~\ref{sec:cases}, through bounded recalibration and local perturbation, and the remainder run over the entire integer input space, through the full enumeration, the consequence-overlap ablation, the subcomponent-weight sweep, and the endpoint and floor sensitivity. None requires data beyond the framework itself. The illustrative robustness set comprises the six operational case-study assets, the three retrospective scenarios, and the three Triton path nodes, twelve scored profiles of which eleven are distinct, since the Triconex safety controller is scored both as a standalone incident and as a node on the Triton attack path; the external data-feed dependency is a supply-chain-screening demonstration and is not part of this robustness set. The small-sample figures below are read as descriptive of these constructed profiles rather than as independent observations. We distinguish three sources of tier uncertainty and report each against the analysis that produces it. The local assignment range moves any one evidence-uncertain input by a single anchor level with the encodings and the scenario held fixed, and is reported in the stability column of Table~\ref{tab:cases} and in Section~\ref{sec:allocation}. Encoding sensitivity holds the anchor levels fixed and varies the numeric value assigned to each interior level, and is the bounded recalibration reported below. Scenario sensitivity varies the permissions, corroboration, and consequence assumptions that decide which anchor level an asset receives, and is the disputed-reading analysis of Section~\ref{sec:cases}. The three can disagree for one asset, since a profile stable under the local assignment range can still be encoding-sensitive or scenario-sensitive, so a result under one is not read as a statement about the others.

\textit{Encoding robustness.} Section~\ref{sec:measurement} commits to a constructed value scale whose interior levels carry residual calibration uncertainty. We represent that uncertainty by drawing monotone recalibrations of the scale in which the interior level values move within $\pm 0.4$ of their nominal positions while the endpoints stay fixed, and we recompute every tier under $8000$ such recalibrations. Each recalibration fixes the endpoints and draws the three interior anchor values uniformly within $\pm 0.4$ of their nominal positions subject to strict monotonicity, mapping each integer level directly to its recalibrated anchor value, with one such recalibration of the shared value scale applied to all dimensions in each draw and applied to the integer sub-components before $T$ and $S$ are formed, so the band represents a calibration uncertainty of at most four-tenths of a level at each interior anchor. The reporting thresholds are held fixed at $2$, $3$, and $4$ throughout, so the experiment measures the sensitivity of the tiers to re-encoding against the existing policy cutpoints rather than to cutpoints that move with the recalibrated anchors. We report retention on the governing exposure tier, the band of $G_k$. Profiles more than one resolution floor from a boundary on $G_k$, among them the two Critical case-study assets, the operator assistant and the FL aggregator, retained their exposure tier in at least $95\%$ of the recalibration draws, so the Critical assignment that drives the case-study result is robust under the recalibration tested. Profiles within one floor of a boundary, among them the forecasting service, the distribution automation platform, the DER platform, and the near-boundary controller classes, change exposure tier in a non-trivial fraction of recalibrations, up to about one in three for the profiles closest to a boundary, and are therefore flagged as encoding-sensitive and reported as tier-indeterminate rather than as a precise point tier, with per-asset recalibration tier sets recommended for deployment reporting below but not tabulated in the present analysis. This is the illustrative-set counterpart of the whole-space figure below, that $8.0\%$ of profiles change exposure tier under the same recalibration, where this figure is the mean over the recalibration draws of the proportion of profiles whose exposure tier differs from its nominal tier, and it contrasts with arbitrary monotone relabeling, under which tiers are not preserved at all, the expected behavior of any multiplicative score on a purely ordinal scale and the reason the framework commits to the constructed value reading.

\textit{Joint random perturbation.} For the case-study assets, we draw $2\times10^{5}$ perturbations that move every scored input simultaneously by an independent one-level draw clipped at the scale ends, in contrast to the single-input neighborhood of Section~\ref{sec:allocation} that moves one input at a time. Under this joint perturbation the inherent exposure tier $G_k$ is comparatively stable away from a boundary, retained in $85.3\%$, $73.4\%$, $84.0\%$, $79.5\%$, and $86.0\%$ of draws for the five non-boundary operational assets and in $59.9\%$ for the near-boundary DER platform. The recovery-adjusted band $P_k$ is less stable, because the resilience discount pulls scores toward the $4.0$ cutpoint, so the operator assistant retains its recovery-adjusted band in $55.7\%$ of draws and the FL aggregator in $44.8\%$, both sitting within one resolution floor of the recovery-adjusted Critical boundary. This supports treating near-boundary recovery-adjusted results as tier-indeterminate rather than as a precise ordering. The two Critical exposure tiers on $G_k$, at $4.44$ and $4.32$, lie well above the Critical boundary and are not near-boundary on the exposure axis. Under the $8000$ monotone recalibrations above, the FL aggregator retains its recovery-adjusted band in about $0.70$ of draws against at least $0.95$ for the profiles more than one resolution floor from a boundary, and exposure-tier stability over the whole space is the $8.0\%$ figure below. These recalibration figures measure sensitivity to re-encoding the value scale and are a distinct quantity from the joint-perturbation figures above, which measure sensitivity to one-level input disagreement; we report the two separately.

\textit{Subjective-dimension sensitivity.} To bound how far the exposure tier can move under rubric-based scoring differences, pending the human inter-rater study of Section~\ref{sec:discussion}, we vary only the three judgment-heavy dimensions, opacity, autonomy, and propagation exposure, by one level in either direction while holding the countable dimensions fixed, and record the share of the $3^{3}$ combinations that keep the exposure tier. The six case assets keep their tier in $96.3\%$, $88.9\%$, $92.6\%$, $81.5\%$, $85.2\%$, and $66.7\%$ of combinations, the near-boundary DER platform being the most sensitive, and the retrospectives in $70.4\%$, $44.4\%$, and $81.5\%$ for SolarWinds, Triton, and Pipedream, the near-boundary Triton again the most sensitive. This enumeration weights all single-level combinations equally and does not model correlated assessor bias, which only a human study can measure, so it is a sensitivity bound on subjective scoring rather than a measure of inter-rater reliability.

\textit{Full input-space analysis.} The illustrative profiles are too few and too internally designed to characterize the scoring rule, so we also evaluate the rule over its integer input space. Threat pressure and supply-chain exposure are arithmetic means of three sub-components each, so the operational inputs are the ten integer dimensions, namely $I$, the three threat sub-components, the three supply-chain sub-components, $A$, $\kappa$, and $R$, and the derived $T$ and $S$ are fractional. Enumerating all $5^{10} = 9{,}765{,}625$ combinations and scoring every one characterizes the rule over all discrete anchor combinations admissible under the specified equal-weight, independent sub-component construction, rather than over an integer approximation to $T$ and $S$, and it is not a prevalence model of real utility asset profiles. Figures that depend on resilience are computed over the full $5^{10}$ space, while exposure-tier figures, which are independent of $R$, are computed over its $5^9$ projection. The tier boundaries are the images of the uniform integer anchor profiles, where $T$ and $S$ are integer, and are then applied to the fractional aggregates that arise in general. The resulting whole-space tier proportions under uniform enumeration are summarized in the box below.

\begin{propbox}[title=Whole-space tier proportions under uniform enumeration]
\footnotesize
\textbf{Inherent exposure tier} ($5^{9}$ profiles):\quad Critical $2.0\%$ \ \textbar\ \ High $31.9\%$ \ \textbar\ \ Medium $57.6\%$ \ \textbar\ \ Low $8.5\%$.\\[2pt]
\textbf{Recovery-adjusted band} ($5^{10}$ profiles):\quad Critical $0.6\%$ \ \textbar\ \ High $18.2\%$ \ \textbar\ \ Medium $61.4\%$ \ \textbar\ \ Low $19.9\%$.
\end{propbox}

Critical profiles are rare on both axes, and about $40.4\%$ of profiles lie within the $0.2$ reporting convention of a recovery-adjusted band boundary, which is near-boundary indeterminacy rather than a pairwise tie under the rule of Section~\ref{sec:allocation}. Under the bounded recalibration above, $8.0\%$ of profiles change exposure tier, which characterizes tier sensitivity across the full discrete input space rather than only the eleven illustrative profiles. The band of the recovery-adjusted score $P_k$ differs from the band of the inherent aggregate $G_k$ for $27.8\%$ of profiles, which is why resilience is reported as a separate axis in Section~\ref{sec:allocation} rather than allowed to set the intervention tier. Additive and geometric aggregation assign different recovery-adjusted bands for $21.6\%$ of profiles, fewer than over an integer grid because averaging the sub-components reduces dispersion, so the choice of aggregator is consequential without being the dominant design decision. This enumeration is more informative about the stipulated scoring rule than small-sample correlations among constructed profiles, which could not support claims about construct overlap.

Under the $0.2$ convention $40.4\%$ of profiles lie within one reporting floor of a recovery-adjusted band boundary, while on the inherent aggregate the profile-specific symmetric envelope of width $\max_{z}|G(z)-G(x_k)|$, a conservative over-estimate used here only as a whole-space summary rather than the exact single-input range reported for the case-study assets, places $67.0\%$ of profiles within one envelope of a boundary. Neither is a prevalence estimate, since both come from uniform enumeration. Both show that the four-band scheme has limited discriminatory resolution under its own constructed scale, which is why the framework forms assurance-review cohorts and surfaces evidence gaps rather than producing a fine-grained rank order. Deployment should report each asset's tier interval, the set of bands its score occupies across the bounded recalibration and level-1 endpoint replacement of this section, reporting an asset spanning two bands as spanning them rather than assigning it to one.

\textit{Consequence-overlap ablation.} The separable trade-off structure of Section~\ref{sec:properties} leaves the overlap among operational impact, autonomy, and propagation exposure unsettled by correlation alone. We report how the multiplicative treatment behaves over the whole space by comparing the Critical exposure-tier rate under the alternative consequence architectures of Table~\ref{tab:ablation}. Pinning autonomy or propagation exposure to level~1 drives the Critical rate from $2.0\%$ to zero, but this is an algebraic consequence of the geometric mean, since a single floored dimension caps the aggregate at $(1 \cdot 5^4)^{1/5} = 3.62$, below the Critical boundary, so it illustrates the strong low-value penalty of the model rather than establishing empirical nonredundancy of the dimensions. The comparators that change the consequence architecture collapse the three consequence dimensions into one factor $C$ scored in a three-factor geometric mean $(C\cdot T\cdot S)^{1/3}$, with $C=\max(I,A,\kappa)$ for the maximum composite and $C=I$ for the impact-only variant, which raise the Critical rate to $8.5\%$ and $3.8\%$ respectively, both above the full model's $2.0\%$. These comparators change both the overlap treatment and the effective weighting, since a single consequence factor in a three-factor root carries weight $1/3$ rather than the $3/5$ the three dimensions carry in the full model, so the higher rates reflect that combined change rather than isolating the effect of overlap. When the collapsed consequence factor is instead weighted $3/5$ to match the full model, the Critical rate is $27.1\%$ for the maximum composite and $11.4\%$ for the impact-only variant, so matching the total consequence weight removes the weighting difference and compares the alternative consequence-aggregation structures directly, the separate-factor treatment assigning fewer profiles to the Critical tier. We therefore read Table~\ref{tab:ablation} as a sensitivity comparison across consequence architectures, present the current form as one architecture among several selected provisionally because no preference elicitation yet establishes the preferred structure, and record the residual overlap as a limitation in Section~\ref{sec:discussion}. PROMETHEE~II with equal weights and a linear preference function (threshold $p=4$) produces a compatible ordering for the case-study assets, with equal net flows for the distribution-automation platform and the edge detector. Under this linear specification the preference function does not saturate over the $[1,5]$ range, so the net-flow ordering coincides with the equally weighted arithmetic aggregation of the criteria rather than reproducing the connected-component cohorts, and its agreement with the geometric ordering on these assets is expected rather than an independent confirmation of the multiplicative form. One further alternative keeps impact as the base and treats autonomy and propagation as bounded amplifiers, and we do not score it here because it requires a renormalized consequence sub-model that keeps the composite within the value range, so we leave it to future work.

\begin{table*}[htbp]
\centering
\footnotesize
\setlength{\tabcolsep}{6pt}
\renewcommand{\arraystretch}{1.2}
\caption{Consequence-architecture variants with the Critical exposure-tier rate over the input space where computed.}
\label{tab:ablation}
\begin{tabular}{l l c p{4.4cm}}
\toprule
\headrow
\hdr{Model} & \hdr{Consequence treatment} & \hdr{Critical} & \hdr{Assumption} \\
\midrule
Current LASER (adopted) & $I,A,\kappa$ as separate factors & 2.0\% & Distinct decision values; partial compensation \\
Maximum composite ($w{=}1/3$) & $C = \max(I,A,\kappa)$ & 8.5\% & One consequence value; no repeated weighting \\
Impact-only ($w{=}1/3$) & $C = I$ & 3.8\% & Authority and reach as explanatory fields \\
Maximum composite ($w{=}3/5$) & $C = \max(I,A,\kappa)$, weight-matched & 27.1\% & Controls for total consequence weight \\
Impact-only ($w{=}3/5$) & $C = I$, weight-matched & 11.4\% & Controls for total consequence weight \\
\bottomrule
\end{tabular}%

\end{table*}

\textit{Subcomponent weight sensitivity.} Threat pressure and supply-chain exposure combine their sub-components by an arithmetic mean under equal sub-weights, which is a modeling choice rather than a measured equivalence, so we test it over the full sub-component space. Doubling the weight on any one of the three threat or three supply-chain sub-components relative to unit weights on the other two, and recomputing the exposure tier across the $5^{9}$ grid of the nine integer inputs that enter $G$, moves the tier for $4.5\%$ of profiles. The three sub-components enter each mean symmetrically, so this figure is identical whichever sub-component is emphasized, which makes it an exact and reproducible measure rather than a sample. The magnitude sits below the $8.0\%$ recalibration figure, so sub-weight choice is consequential but not dominant, and scores reported near a boundary should state the sub-weights used.

\textit{Endpoint and floor sensitivity.} The geometric aggregation is sensitive to the value assigned to the scale floor, which Section~\ref{sec:measurement} fixes at~1. Changing that level-1 value under the same higher anchors, to~0.5 and to~2, which alters the endpoint rather than translating the whole scale, moves the exposure tier for $20.0\%$ of profiles when the floor is lowered to~0.5 and $28.4\%$ when it is raised to~2, a larger effect than the bounded interior recalibration because the floor is the most influential point of a geometric aggregate, while the Critical share stays near $2$ percent, at $1.8\%$ for the lowered floor and $2.6\%$ for the raised one. The floor value is therefore a disclosed value-model parameter whose influence, though larger on the lower tiers than that of interior recalibration, leaves the top-tier rate close to its nominal level.

\textit{Reproducibility.} The input-space enumeration, the subcomponent-weight sweep, and the endpoint and floor relocation are deterministic over the $5^{10}$ grid and its projections, while the recalibration and local-perturbation analyses draw from the distributions stated above under a fixed random seed, with sample sizes of $8000$ recalibrations and $2\times10^{5}$ perturbation draws, and the figures from these two analyses are reported to one decimal place. The floor relocation replaces the level-1 value~$1$ with $0.5$ and with $2.0$ while holding the other anchor values fixed and recomputing $G$, where the replacement by $2.0$ merges levels~1 and~2 numerically, a non-strict encoding that reduces their discrimination and is reported as a stress case rather than a recommended scale, and the joint random perturbation moves each scored integer input independently by a draw uniform on $\{-1,0,+1\}$ clipped to $[1,5]$. The per-asset exposure ranges shown graphically in Fig.~\ref{fig:assurmap}, and summarized by the stability column of Table~\ref{tab:cases}, are exact enumerations of the single-input neighborhood rather than sampled quantities, so they carry no seed dependence. Bands are half-open with a score of $4.0$ assigned to Critical. Scoring reproducibility, whether two analysts assign the same anchor level to the same asset, is the distinct and harder question this work does not establish and which the inter-rater study of Section~\ref{sec:discussion} addresses.

\subsection{Tier Bands and Scoring Anchors}

The governing assurance tier is the band of the inherent aggregate $G_k$, which we call the exposure tier. The recovery-adjusted priority $P_k$ may also be assigned a band for descriptive comparison, and both bands use the same cutpoints, with Low below 2, Medium from 2 to 3, High from 3 to 4, and Critical at 4 and above. As shown in Section~\ref{sec:properties}, these boundaries are normative thresholds aligned to uniform anchor profiles rather than empirically calibrated cutpoints. The boundary at $c$ is the score of an asset sitting at anchor level $c$ on every dimension with no resilience credit, so a Critical assignment states that the compensatory aggregate is at least that of a uniform level-4 profile, and level 4 carries the anchor meaning given in Table~\ref{tab:anchors_top}. Thus a Critical score is a statement about the aggregate rather than a componentwise claim, since it does not assert that every dimension is at level 4 or above, and a balanced profile and a dispersed one can reach the same tier. The bands move with the anchors, so an organization that recalibrates the anchors in deployment recalibrates the bands as well. This deployment recalibration, in which the anchors and the cutpoints that track them move together, is distinct from the fixed-cutpoint sensitivity analysis of Section~\ref{sec:stability}, which holds the cutpoints at $2$, $3$, and $4$ while perturbing only the interior anchor values so as to isolate the sensitivity of the tiers to re-encoding. Because these boundaries are images of uniform anchor profiles on a continuous score rather than ordinal cutpoints multiplied together, the ordinal-multiplication pathology identified by Cox~\cite{cox2008} does not apply if the constructed value-scale assumptions of Section~\ref{sec:measurement} hold, and Section~\ref{sec:stability} reports the residual sensitivity of the tiers to the calibration of that scale. Residual boundary sensitivity is real, and Section~\ref{sec:allocation} handles it with an explicit resolution floor rather than by treating the cutpoints as sharp. Equal weights are the default used throughout, the standard choice under weak or absent elicited preference information in composite-indicator practice \cite{oecd2008ci}, and Proposition~\ref{prop:elast} makes the choice transparent, since under equal weights every dimension carries the same elasticity $1/5$. Organizations with articulated priorities may elicit weights through AHP or develop and review anchor definitions and weighting judgments through Delphi procedures. The tier boundaries and the resilience bound $\beta \le 1/5$ are normative design parameters, chosen for interpretability and conservatism, and are not calibrated against operational loss, compromise probability, or utility investment thresholds.

\subsection{From Score to Allocation}
\label{sec:allocation}

Assets are grouped by their exposure tier, the band of the inherent aggregate $G_k$, and tiers are addressed in descending order, while an override flag places its asset in mandatory review regardless of this tier order, so override urgency is a separate governance track rather than a position in the tier queue. Within a tier the recovery-adjusted priority $P_k$ gives an exposure-weighted ordering of assets for recovery-improvement review, not an estimate of the benefit, cost-effectiveness, or urgency of a particular recovery intervention, and assets whose $P_k$ values differ by less than the reporting resolution are treated as tied rather than ranked. The resolution is profile-specific and is defined on each axis separately. For a profile $x_k$ let $\mathcal{N}_k$ be the neighborhood reached by moving any one evidence-uncertain dimension up or down by one anchor level, with the fractional $T$ and $S$ recomputed from their integer sub-components and the resilience level held fixed, so both ambiguities are conditional on the recorded resilience level and recovery-evidence uncertainty is treated separately, as Section~\ref{sec:discussion} notes. The exposure range of a profile is the interval $[\min_{z \in \mathcal{N}_k} G(z),\ \max_{z \in \mathcal{N}_k} G(z)]$ of aggregates attained over the neighborhood, and the recovery-adjusted resolution is $\Delta_k^{P} = \max_{z \in \mathcal{N}_k}|P(z) - P(x_k)|$. The exposure tier is reported as near-boundary when this range crosses a tier boundary and as locally stable otherwise, which reports the attainable range directly rather than a symmetric envelope about the nominal score that could extend past the neighborhood on one side. Two assets in the same exposure tier are treated as tied on recovery-adjusted priority when $|P_a - P_b| < \max(\Delta_a^{P}, \Delta_b^{P})$. This pairwise criterion need not be transitive, so a tie cohort is formed as a connected component of the graph whose edges are these pairwise ties and is reported without an internal order. Proposition~\ref{prop:elast} gives the local scale, since near the Critical boundary a one-level move from 3 to 4 in one equally weighted dimension changes $\ln G$ by $\tfrac{1}{5}\ln(4/3) \approx 0.058$, roughly $0.2$ in score, while the largest adjacent-level shift, from 1 to 2, is $\tfrac{1}{5}\ln 2 \approx 0.139$. For the case-study assets $\Delta_k^{P}$ ranges from $0.19$ to $0.26$, so $0.2$ is a rounded case-study reference rather than a universal resolution, and the operator assistant and FL aggregator, separated by $0.12$, fall in one cohort under the connected-component rule. Real disagreement spans several dimensions and may be correlated, so the empirical resolution may be larger, and its magnitude is unknown until the study of Section~\ref{sec:discussion} is done. Within a tier the framework reports each profile's per-dimension scores as a descriptive profile relative to the anchors, without claiming to rank where intervention matters most, since distance to a ceiling is not attainable reduction. It does not estimate control cost or effectiveness, optimize investment, or prescribe a unique mitigation, since whether a given control can move a dimension, and at what cost, lies outside the model. We leave a control-allocation extension, which would maximize the score reduction $\Delta P(u)$ over a control set $u$ subject to a budget constraint $\mathrm{Cost}(u) \le B$, to future work.

The outputs an assessment produces map to distinct dispositions, which Table~\ref{tab:decision} records so that a reader can tell what each result suggests. The mapping keeps the exposure tier, the override, and the resolution floor as separate inputs rather than collapsing them into a single rank, so an override escalates whatever the tier and a near-boundary result is reported as indeterminate rather than ranked. These dispositions are proposed workflow prompts for evaluation and are not validated prescriptions for utility resource allocation, consistent with the status of the framework as a candidate method pending the inter-rater and external validation of Section~\ref{sec:discussion}.

\begin{table*}[htbp]
\centering
\footnotesize
\setlength{\tabcolsep}{6pt}
\renewcommand{\arraystretch}{1.2}
\caption{Suggested pilot dispositions for each LASER output, proposed for evaluation rather than validated for deployment.}
\label{tab:decision}
\begin{tabular}{p{4.2cm} p{4.5cm} p{5.6cm}}
\toprule
\headrow
\hdr{LASER output} & \hdr{Meaning} & \hdr{Suggested disposition for pilot use} \\
\midrule
Critical exposure tier & Highest exposure cohort, subject to override and uncertainty rules & Candidate for detailed assessment \\
\rowcolor{zebra} Override flag, any tier & Mandatory review under the adopted override rule & Enter mandatory review regardless of tier \\
High exposure tier, no override & Planned assurance assessment & Candidate for planned assessment \\
\rowcolor{zebra} Medium or Low exposure tier & Monitoring or locally defined assessment & Candidate for monitoring, subject to local policy \\
Near a boundary & Indeterminate tier & Seek additional evidence before disposition \\
\bottomrule
\end{tabular}%

\end{table*}

\section{Case Study and Retrospective Scoring}
\label{sec:cases}
\subsection{Case Study: Substation Edge Analytics}
\label{sec:case}

We illustrate the protocol using one connected utility deployment that spans all five layers and invokes all four assignment rules. It instantiates a subset of the assets sketched in Fig.~\ref{fig:depgraph} rather than every node shown there. The topology is informed by patterns reported for smart-grid federated-learning and edge--cloud deployments~\cite{nguyen2021flsurvey,su2022securefl}, but it remains illustrative rather than a representative utility inventory, as Section~\ref{sec:discussion} notes.
\begin{table*}[htbp]
\centering
\caption{Case-study asset scores, exposure and recovery-adjusted bands, and broad override flags.}
\label{tab:cases}
\footnotesize
\setlength{\tabcolsep}{2.5pt}
\renewcommand{\arraystretch}{1.15}
\begin{tabular}{l l N N N N N N c c c c c c}
\toprule
\headrow
\hdr{Asset} & \hdr{Layer} & {\hdr{$I$}} & {\hdr{$T$}} & {\hdr{$S$}} & {\hdr{$A$}} & {\hdr{$\kappa$}} & {\hdr{$R$}} & {\hdr{$G_k$}} & {\hdr{$P_k$}} & \hdr{Exp.\ tier} & \hdr{Local-input stab.} & \hdr{Rec.\ band} & \hdr{Override} \\
\midrule
Operator assistant & L4 & 5 & 4.33 & 4.00 & 4 & 5 & 2 & 4.44 & {\bfseries 4.22} & \Crit & stable & \Crit & \checkmark \\
\rowcolor{zebra}
FL aggregator & L5 & 4 & 4.33 & 4.33 & 5 & 4 & 2 & 4.32 & {\bfseries 4.10} & \Crit & stable & \Crit & \checkmark \\
Forecasting service & L5 & 3 & 4.00 & 4.33 & 3 & 4 & 3 & 3.62 & {\bfseries 3.26} & \Highb & stable & \Highb & -- \\
\rowcolor{zebra}
Dist.\ automation & L3 & 4 & 3.33 & 3.67 & 4 & 4 & 3 & 3.79 & {\bfseries 3.41} & \Highb & stable & \Highb & -- \\
Edge detector & L1 & 5 & 3.67 & 3.33 & 4 & 3 & 3 & 3.74 & {\bfseries 3.37} & \Highb & stable & \Highb & \checkmark \\
\rowcolor{zebra}
DER platform & L2 & 3 & 3.00 & 4.00 & 3 & 3 & 4 & 3.18 & {\bfseries 2.70} & \Highb & near-bnd. & \Medb & -- \\
\addlinespace
Data-feed provider\textsuperscript{\S} & L5 & 3 & 2.33 & 4.00 & 2 & 2 & 3 & 2.57 & {\bfseries 2.31} & \Medb & stable & \Medb & --\textsuperscript{\S} \\
\bottomrule
\end{tabular}

{\footnotesize\raggedright \checkmark{} denotes mandatory review under the broad override. Under the typed policy of Table~\ref{tab:override}, the operator assistant triggers safety and systemic-propagation reviews, the FL aggregator an autonomous-control review, and the edge detector a safety review, while the data-feed dependency~(\S) triggers only the typed supply-chain review. Within-tier tie cohorts carry no internal ordering, and the override mandates review without reordering a cohort, so the edge detector, the utility's administratively designated AI deployment, remains tied with the distribution automation and forecasting services despite its override.\par}
\end{table*}

The utility in this case operates anomaly detection at substation gateways and load forecasting in the cloud, with the two sharing infrastructure. At the substations, IIoT gateways and edge accelerators run a local anomaly model over relay and PMU telemetry, and the flagged events feed a distribution automation platform at L3 that performs fault localization and automated feeder reconfiguration. The same gateways compute federated learning updates, which a vendor-managed aggregator in the cloud combines into a global model that is redistributed to every substation. Separately, a cloud forecasting service trained on advanced metering infrastructure (AMI) telemetry and external weather and market feeds produces day-ahead forecasts consumed by the DER scheduling platform~\cite{elnady2026}. In the control center, an operator assistant surfaces both the anomaly flags and the forecast deviations alongside EMS state, and operators act on its ranking under time pressure. The supply chain beneath this spans gateway firmware from a single OEM, edge accelerator silicon, an over-the-air update channel, public container images, third-party machine learning libraries, a vendor-managed model registry, and the external data feeds.

\textit{Layer assignment.} Algorithm~\ref{alg:assign} resolves the six operational assets and invokes all four rules. The edge anomaly model executes on field devices, so the IIoT-edge rule assigns L1 as primary, with L5 recorded as the secondary layer because the aggregator determines what those devices execute. The forecasting service falls to the cloud rule at L5, with L2 as the secondary layer where the schedules are acted upon. The operator assistant consumes L5 services but directly governs operator workflows, so the governance rule places it at L4 rather than L5. The FL aggregator, assessed with the vendor-managed model registry inside its asset boundary, is scored at L5 in its own right, since it is the layer on which the L1 assets depend, and the DER scheduling platform and the distribution automation platform are placed at L2 and L3 respectively by the consequence fallback. Layer assignment localizes each asset and frames which supply-chain surface and consequence context it is scored against, rather than entering the aggregate of Eq.~\ref{eq:wgm} as a layer term, so the scores below differ because the assets and their anchored inputs differ, not because the layer appears in the formula. The asset the utility describes as its AI deployment, the edge detector, is assigned L1, while the infrastructure it depends on is assigned elsewhere. The external data-feed provider, a cloud-resident dependency of the forecasting service, is scored at L5 by the cloud rule and is discussed under the supply-chain override below.

\textit{Scoring.} Table~\ref{tab:cases} reports the six operational assets under equal weights and $\beta = 0.2$, with the layer fixed by the clause of Algorithm~\ref{alg:assign} identified above, and a seventh row adds the supply-chain dependency discussed under the override below. The table lists the inherent assurance exposure $G_k$ with its exposure tier, the recovery-adjusted priority $P_k = G_k\,\delta(R_k)$ with its band, and the override flag of Section~\ref{sec:veto}, where the exposure tier governs the assurance response and the override is not removed by resilience credit. The sub-component means $T_k$ and $S_k$ are formed without intermediate rounding, so a reader reconstructing an aggregate from the two-decimal $T$ and $S$ shown in the tables may see a last-digit difference; for reproducibility the sub-components $(\mathrm{TAA},\mathrm{EVP},\mathrm{HAI})$ and $(D,O,C)$ by asset are the operator assistant $(5,4,4),(4,4,4)$, the FL aggregator $(5,4,4),(5,4,4)$, the forecasting service $(4,4,4),(5,4,4)$, the distribution automation platform $(4,3,3),(3,4,4)$, the edge detector $(4,4,3),(3,3,4)$, the DER platform $(3,3,3),(4,4,4)$, and the external data-feed provider $(3,2,2),(3,5,4)$. The propagation inputs use constructed downstream counts consistent with the fan-out anchors, approximately more than one hundred points for the operator assistant, forty substation endpoints for the FL aggregator, thirty consumers each for the forecasting service and the distribution automation platform, around a dozen for the edge detector and the DER platform, and two for the data-feed dependency, each read under the stated assumption that consumers act on the output without independent corroboration. Table~\ref{tab:anchorderiv} records the permissions, downstream reach, and consequence pathway behind the authority and consequence scores, so each assignment can be audited against the stated evidence rather than taken on assertion. For the operator assistant, with $I=5$, $T=4.33$, $S=4.00$, $A=4$, $\kappa=5$, and $R=2$, the inherent aggregate is $G=4.44$ and, with $\delta(2)=0.95$, $P_k=4.22$. The edge detector at L1 scores 3.37 despite a level-5 impact rating, shared with the operator assistant and assigned because a compromised substation detector can mask a developing fault. The score stays this modest because its dependency surface is comparatively narrow and it retains a documented fallback exercised occasionally. The FL aggregator reaches 4.10, driven by broad vendor concentration, the highest autonomy rating under the constructed assumption that redistributed models can alter endpoint detection or control behavior without independent per-site behavioral validation or operator approval, since signing verification establishes provenance rather than safe behavior \cite{fang2020fl}, and rarely exercised failover. It executes without a per-site validation gate or an effective independent constraint, which places it at autonomy level~5 rather than the level~4 of a controller whose actions stay within a predetermined scope; its fleet-wide reach is scored separately as propagation exposure $\kappa$ and is not folded into the autonomy rating. The operator assistant reaches 4.22 on control-center impact and interconnect-scale propagation exposure. The forecasting service scores a recovery-adjusted 3.26 under an advisory autonomy of level~3, the L3 distribution automation platform 3.41 on reliability-critical impact and automated reconfiguration authority with a documented fallback exercised occasionally, and the DER platform a recovery-adjusted 2.70. The DER platform is the one asset in the case whose two bands differ, since its inherent aggregate $G_k = 3.18$ places it in the High exposure tier while its documented fallback to conventional scheduling pulls the recovery-adjusted band to Medium, and under the two-axis reading of Section~\ref{sec:allocation} the High exposure tier governs the attention it receives. The stability column of Table~\ref{tab:cases} reports the local assignment range of Section~\ref{sec:stability}, marking an asset locally stable when the exact range of its inherent aggregate over the single-input neighborhood of Section~\ref{sec:allocation} stays within one tier and near-boundary otherwise. The two Critical assets and three of the four High operational assets are locally stable in this sense, while the DER platform is near-boundary between Medium and High. This local-assignment-range stability is distinct from, and narrower than, the encoding sensitivity of Section~\ref{sec:stability}, under which a larger set of profiles, among them the forecasting service and the distribution automation platform, are encoding-sensitive and can change tier, so an asset locally stable here may still be encoding-sensitive there.

\begin{table*}[htbp]
\centering
\footnotesize
\setlength{\tabcolsep}{4pt}
\renewcommand{\arraystretch}{1.25}
\caption{Scenario-to-anchor derivation for the case-study assets; the final column names the most disputed reading per asset.}
\label{tab:anchorderiv}
\resizebox{\textwidth}{!}{%
\begin{tabular}{l p{4.3cm} p{3.1cm} p{4.6cm} p{3.2cm}}
\toprule
\headrow
\hdr{Asset} & \hdr{Action pathway and permissions ($A$)} & \hdr{Downstream reach ($\kappa$)} & \hdr{Consequence pathway and independent check ($I$)} & \hdr{Most disputed reading} \\
\midrule
Operator assistant & Ranks items operators act on under time pressure; advisory by design, effective authority $A=4$ under a documented pro-forma-approval assumption & Control-center reach, $\kappa=5$ & Masked action on EMS state, $I=5$; operator review assumed weakened under time pressure & $A=4$ vs.\ $2$--$3$ if review is effective \\
\rowcolor{zebra} FL aggregator & Redistributes signed global models to all endpoints with no per-site validation or operator approval, $A=5$ & Every substation endpoint, $\kappa=4$ & Altered endpoint behavior, $I=4$; no per-site check & $A=5$ weak-configuration assumption \\
Forecasting service & Day-ahead forecasts shape scheduling; automation in the loop, no direct actuation, $A=3$ & DER scheduling and dispatch, $\kappa=4$ & Forecast error reaches scheduling, $I=3$; partial schedule review & Opacity of external feeds ($S$) \\
\rowcolor{zebra} Distribution automation & Executes automated fault location, isolation, and service restoration (FLISR), $A=4$ & Feeder segments reconfigured, $\kappa=4$ & Reliability-critical misoperation, $I=4$; manual fallback aids recovery ($R=3$), not a preventive check & Encoding-sensitive near the Critical boundary \\
Edge detector & Flags carry into the L3 platform's automated reconfiguration, $A=4$ & The reconfiguration it feeds, $\kappa=3$ & Masking a developing fault, $I=5$ (assumes protection not independent); $I=4$ if it is & $I=5$, sole basis of its override \\
\rowcolor{zebra} DER platform & Dispatches on operator-approved schedules, approval per schedule not just exceptions, $A=3$ & DER fleet it schedules, $\kappa=3$ & Sub-optimal dispatch, $I=3$; conventional fallback ($R=4$) & Near a Medium--High boundary \\
\addlinespace
External data-feed provider & Data input to scheduling, no control authority, $A=2$ & Forecasting and DER scheduling, $\kappa=2$ & Forecast bias, $I=3$; partial schedule review & $O=5$ opacity, sole basis of its typed supply-chain escalation \\
\bottomrule
\end{tabular}%
}
\end{table*}

\begin{figure*}[htbp]
\centering
\includegraphics[width=\textwidth]{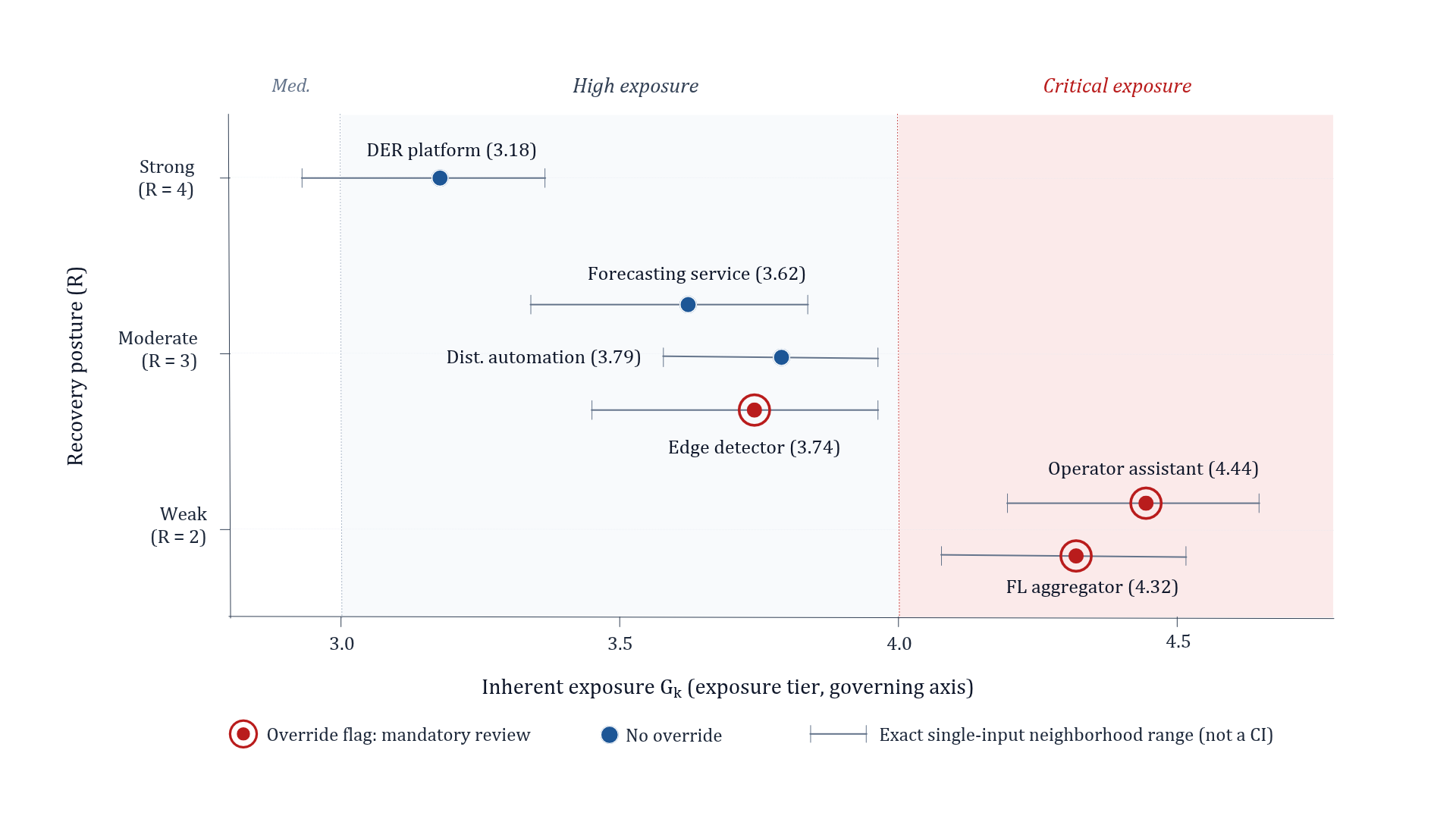}
\caption{Case-study assurance map of the six operational assets by inherent exposure (horizontal bars give the single-input exposure range) and recovery posture, with override-flagged assets ringed.}
\label{fig:assurmap}
\end{figure*}

\textit{Allocation.} Applying the rule of Section~\ref{sec:allocation}, two assets occupy the Critical band and are separated by 0.12, which is below the analytical resolution floor of roughly 0.2. The framework therefore does not rank them; the appropriate reading is that the operator assistant and the FL aggregator together form the highest exposure-tier cohort, not that the assistant leads. The forecasting service, the distribution automation platform, and the edge detector form a second, High-exposure cohort whose recovery-adjusted scores fall within one resolution floor of one another ($3.41$, $3.37$, $3.26$) and are reported as tied rather than ranked, so the edge detector, where the utility's AI program is administratively located, is not separated from its peers by the framework even though it carries the override. Reported as the two-axis output of Section~\ref{sec:allocation}, the governance pairs are Critical exposure with weak recovery for the operator assistant and the FL aggregator, High exposure with moderate recovery for the forecasting service, the distribution automation platform, and the edge detector, and High exposure with strong recovery for the DER platform. Within the aggregator the per-dimension scores give a descriptive profile of where it sits relative to the anchors, which we do not read as a ranking of where intervention matters most, since distance to a ceiling is not attainable reduction. Autonomy is a design property at its ceiling, and impact and propagation exposure are consequence properties, which in practice are typically addressed by structural or architectural controls, though segmentation and output corroboration can reduce propagation exposure, human-in-the-loop controls and command interlocks can reduce autonomy, and fail-safe logic and isolation can reduce operational impact. Moving the aggregator from $R = 2$, meaning failover exists but is rarely exercised, to $R = 4$, meaning failover is exercised on a schedule, changes $\delta$ from 0.95 to 0.85 and the recovery-adjusted priority $P_k$ from 4.10 to 3.67. This lowers the priority through faster recovery and does not reduce the underlying exposure, since the pre-resilience aggregate $G_k$ is unchanged, and because the aggregator holds autonomy at level~5 the override of Section~\ref{sec:veto} keeps it under mandatory review whatever its tier. Read this way, the framework separates a recovery-improving change from the underlying structural exposure and the mandatory-review requirement, which both remain visible, rather than estimating the cost or effectiveness of either, which it does not model. For the FL aggregator this failover improves availability recovery but does not address an integrity compromise of a redistributed model, consistent with the resilience limitation of Section~\ref{sec:discussion}, which is a further reason the override holds the asset under mandatory review whatever its recovery posture. Fig.~\ref{fig:assurmap} maps the six operational assets by exposure and recovery posture, with the override-flagged assets ringed, and is interpreted together with the override and near-boundary tie rules; the Medium-exposure data-feed dependency lies below the plotted exposure range and is covered in the text.

\textit{Supply-chain-decided escalation.} Among the six operational assets every override is consequence-based, and none triggers the typed supply-chain row of Table~\ref{tab:override}, which is a property of this constructed case rather than of the framework. To exercise the supply-chain screen we score the external data-feed provider that supplies the forecasting service, a black-box third-party pipeline with opaque provenance. Its inherent aggregate is $G = 2.57$, a robust Medium exposure, and no broad override fires, since its impact, autonomy, and propagation exposure are all below level~5, so the aggregate tier and the broad consequence rule both pass it over. Its opacity reaches level~5, so the typed supply-chain row of Table~\ref{tab:override} escalates it for a supply-chain assurance review. This is the case in which a supply-chain dimension is the sole basis for escalation, and it arises only under the recommended typed policy, not the broad rule, which by design does not screen supply-chain conditions. Whether supply-chain dimensions are decisive more often across a real asset population is an empirical question this single demonstration does not settle.

The governance roll-up $\Gamma(L_j)$ of Section~\ref{sec:framework}, pairing the highest inherent exposure in a layer with the count of its assets flagged under the broad override, summarizes the deployment as L1 $(3.74,1)$, L2 $(3.18,0)$, L3 $(3.79,0)$, L4 $(4.44,1)$, and L5 $(4.32,1)$, so the control-center and cloud layers carry both the highest exposure and the flagged assets, while L1 contributes a flagged but lower-exposure asset through the edge detector's override. The supplier roll-up $\Gamma_{\mathrm{sup}}$ of Section~\ref{sec:framework}, applied to the shared gateway OEM whose firmware the edge detector and the FL aggregator both depend on, is $(4.32, 2)$, so a single-OEM firmware compromise reaches two assets at once, the more exposed of them Critical, a common-mode signal that per-asset scoring alone does not surface. Under the typed policy, the L5 count would instead be two, counting the data-feed dependency, whereas $\Gamma$ as defined uses the broad-override count throughout.

The illustrative scores follow the stated scenario assumptions and rubric, and the headline Critical assignments depend on specific anchor readings, which we make explicit so a reader can test them. The operator assistant is scored at autonomy level~4, read from the counterfactual that a compromised ranking drives operator action under time pressure, which under the effective-authority rule is actuation within the bounded control-center scope rather than merely advisory, and propagation exposure level~5, read from the control-center reach of those actions across the managed footprint. Its Critical exposure tier is more robust than a single disputed reading suggests, since it remains Critical under a human-in-the-loop autonomy of level~3 ($G = 4.20$) or a reduced propagation exposure of level~3 ($G = 4.01$), but falls to the High tier once autonomy is read as advisory at level~2 ($A = 2$, $\kappa = 5$, $G = 3.87$), or when autonomy and propagation are both reduced to level~3 ($A = 3$, $\kappa = 3$, $G = 3.79$), reaching $G = 3.49$ at $A = 2$, $\kappa = 3$. The edge detector is the more fragile call, since it sits in the High tier on every reading ($G = 3.74$, never Critical), so its entire distinguishing status is the override, which rests on the single impact reading $I = 5$; under a level-4 impact the override does not fire and the asset carries no flag, which is itself informative about where the utility's declared AI program sits relative to the infrastructure it depends on. The FL aggregator's level-5 autonomy rests on the stated assumption that redistributed models act without per-site validation. This is the scenario sensitivity of Section~\ref{sec:stability}, a different source of uncertainty from the encoding recalibration of that section, since recalibration perturbs the numeric value assigned to a fixed anchor level while the readings above concern which anchor level a disputed asset should receive, and robustness under the former does not establish the latter. It is this second source that the inter-rater scoring of Section~\ref{sec:discussion} is designed to quantify, and it is why the near-boundary results are reported as tier-indeterminate rather than as a precise ordering.

\textit{Comparison with single-scalar baselines.} To show what the layered, multi-dimensional construction adds, we score the same six operational assets under two single-scalar baselines and compare the orderings in Table~\ref{tab:headtohead}. The additive baseline $P^{\mathrm{add}}_k = \delta(R_k)\sum_i x_{k,i}/5$ keeps all five risk dimensions and the recovery discount but replaces partial compensation with full compensation. The severity baseline $\mathrm{Sev}_k = (I_k + T_k)/2$ is a two-factor impact--threat index, the kind of information a conventional vulnerability-severity score centers on, without autonomy, propagation exposure, supply-chain exposure, recovery, layer context, or an override, and we do not claim it reproduces any specific scheme.

For this constructed case, the additive baseline induces the same ordering as LASER, with the operator assistant and FL aggregator tied at the top within the resolution floor, so the geometric-versus-additive choice is not what differentiates the result; the added dimensions, the layer assignment, and the override are. This is consistent with the full input space of Section~\ref{sec:stability}, where the two aggregations diverge on $21.6\%$ of profiles under the dispersion these low-dispersion assets do not exhibit. The severity index reorders the assets, pulling the edge detector out of the tied High cohort to second on its high impact alone and lowering the FL aggregator, whose exposure rests on the level-5 decision authority and vendor concentration it does not encode. Acting on that ordering would direct assurance at the edge detector, the asset the utility already administers as its AI program, whereas LASER directs attention to the L5 training and distribution infrastructure it depends on, and, under the illustrative typed policy of Table~\ref{tab:override}, flags the aggregator for autonomous-control review and the edge detector for safety review through the override the baselines lack. The comparison illustrates the distinct role of each component and not that the LASER ordering is closer to realized risk. The added dimensions change the numerical exposure and so the ordering, since the severity index drops the autonomy, propagation, and supply-chain information on which the reordered assets differ. The override changes the escalation rather than the ordering, flagging the aggregator for autonomous-control review and the edge detector for safety review whatever their tier. The layer assignment changes neither the number nor the escalation but localizes responsibility and assurance context, recording the edge detector as the utility's administered AI program and the L5 training and distribution infrastructure as the dependency it rests on. The override is a separable policy that could sit on top of any base score, so it is reported only for LASER to show the escalation the single-scalar scores omit by construction rather than to credit the aggregation with it, and the comparison is accordingly read as contrasting whole policy packages rather than as isolating the effect of any single component.

\begin{table*}[htbp]
\centering
\footnotesize
\setlength{\tabcolsep}{6pt}
\renewcommand{\arraystretch}{1.2}
\caption{Case-study assets under LASER and two single-scalar baselines, with the LASER tie cohorts marked.}
\label{tab:headtohead}
\begin{tabular}{l c c c c}
\toprule
\headrow
\hdr{Asset} & \hdr{LASER $G_k$ (exposure tier)} & \hdr{LASER cohort} & \hdr{Additive $P^{\mathrm{add}}$} & \hdr{Severity $\mathrm{Sev}$} \\
\midrule
Operator assistant & 4.44 (Critical, flagged) & Critical cohort & 4.24 & 4.67 \\
\rowcolor{zebra} FL aggregator & 4.32 (Critical, flagged) & Critical cohort & 4.12 & 4.17 \\
Forecasting service & 3.62 (High) & High cohort & 3.30 & 3.50 \\
\rowcolor{zebra} Distribution automation & 3.79 (High) & High cohort & 3.42 & 3.67 \\
Edge detector & 3.74 (High, flagged) & High cohort & 3.42 & 4.33 \\
\rowcolor{zebra} DER platform & 3.18 (High) & High tier, singleton & 2.72 & 3.00 \\
\bottomrule
\end{tabular}%

{\footnotesize\raggedright Cohort labels denote connected-component ties with no internal ordering. The DER platform shares the High exposure tier but forms a separate singleton cohort.\par}
\end{table*}

\subsection{Retrospective Scenarios}\label{sec:validation}
Three documented scenarios illustrate the framework across safety instrumented systems (SIS), utility-adjacent software supply chains, and ICS-targeting capabilities. This exercise shows how the framework applies to real incidents and is not a validation of its accuracy, since the scores are assigned by the authors with knowledge of the outcomes. The cases test the traceability of the scoring logic against documented public information, and they do not test forecasting, calibration, or discrimination between incident and non-incident systems. One methodological hazard has to be dealt with first. The Historical Attack Incidence sub-component measures documented attacks against comparable architectures, so scoring a historical incident with a present-day view of $\mathrm{HAI}$ admits the incident being scored into its own input. The resulting figure is not a prediction the framework could have produced, and comparing it with post-incident severity assessments is close to circular. We reconstruct the historical-incidence input from the record of incidents dated before each event, which restricts the count to pre-event incident dates rather than to information demonstrably available at the time, but the remaining inputs are scored with knowledge of the event, so these are outcome-aware retrospective scores with pre-event historical-incidence inputs rather than scores the framework would have produced beforehand.

\begin{table*}[htbp]
\centering
\setlength{\tabcolsep}{4.5pt}
\caption{Retrospective inherent exposure $G_k$ and recovery-adjusted priority $P_k$ under pre-event historical incidence (equal weights, $\beta = 0.2$).}
\label{tab:retrospective}
\footnotesize
\begin{tabular}{l N N N N N N N N N}
\toprule
\headrow
\textbf{Scenario} & {\textbf{$I$}} & {\textbf{$S$}} & {\textbf{$A$}} & {\textbf{$\kappa$}} & {\textbf{$R$}} & {\textbf{HAI}} & {\textbf{$T$}} & {\hdr{$G_k$}} & {\textbf{$P_k$}} \\
\midrule
SolarWinds (2020) & 4 & 5.00 & 2 & 5 & 2 & 3 & 4.33 & 3.87 & {\bfseries 3.68} \\
\rowcolor{zebra}
Triton (2017)     & 5 & 3.67 & 4 & 5 & 2 & 1 & 3.00 & 4.06 & {\bfseries 3.85} \\
Pipedream (2022)  & 5 & 3.67 & 4 & 5 & 3 & 3 & 4.00 & 4.30 & {\bfseries 3.87} \\
\bottomrule
\end{tabular}
\end{table*}

The reported scores reconstruct only the historical-incidence input to its pre-event value and hold every other input fixed, so they are a pre-event historical-incidence sensitivity analysis rather than a prospective assessment; Table~\ref{tab:retrospective} lists HAI, a sub-component of $T$, separately to show that reconstructed input. The ten inputs $(I,\mathrm{TAA},\mathrm{EVP},\mathrm{HAI},D,O,C,A,\kappa,R)$ are $(4,5,5,3,5,5,5,2,5,2)$, $(5,4,4,1,4,4,3,4,5,2)$, and $(5,5,4,3,4,4,3,4,5,3)$ for SolarWinds, Triton, and Pipedream, with Triton and SolarWinds near the Critical boundary on $G_k$.

Applying this consistently requires the anchor to say what counts as a comparable system. We define the comparison class by \emph{control function}, meaning systems performing the same operational role as the asset assessed, and apply it uniformly, while vendor identity and protocol family are excluded because either would narrow the class until nearly every asset scored 1. Each numeric $\mathrm{HAI}$ uses the five-year record before the incident, with older landmark events recorded as contextual support for the class rather than entering the numeric score. On that criterion SolarWinds sits in the class of software distribution and network management platforms, whose pre-2020 record supports $\mathrm{HAI} = 3$ rather than 4; Triton sits in the class of safety instrumented systems, for which nothing was documented in the five years before 2017, supporting 1 rather than 3; and Pipedream sits in the class of programmable controllers running plant control logic, whose five-year pre-event window of 2017 to 2021 contains the sustained ICS-controller targeting documented in Dragos activity-group reporting \cite{dragos_yir}, supporting $\mathrm{HAI} = 3$ under the control-function rule, with the near-contemporaneous Industroyer2 attack of 2022 and the earlier Stuxnet and 2016 Industroyer events recorded as contextual landmarks outside the pre-event window. The control-function comparison class is a protocol choice rather than a validated empirical taxonomy, and alternate reasonable class definitions should be recorded and tested in the inter-rater evaluation of Section~\ref{sec:discussion}.

Scoring historical incidence against present-day evidence instead admits the incident into its own input, so we keep that ex-post reading out of Table~\ref{tab:retrospective} and report it only as an illustration of combined timing and comparison-class inconsistency, under which the interdicted Pipedream toolkit reads $\mathrm{HAI} = 2$, which also changes the assessment unit from the controller class to the toolkit, and falls to $G_k = 4.22$ and $P_k = 3.80$ while SolarWinds and Triton read $\mathrm{HAI} = 4$ and $3$ for aggregates of $3.93$ and $4.22$. These figures use post-incident knowledge throughout and are not comparable assessments.

\textit{Triton (also TRISIS and HatMan), 2017} \cite{cisa_advisory_triton}. Malware attributed to a state-aligned group reprogrammed Triconex safety instrumented systems through a compromised engineering workstation, and the safety system tripped the plant before physical damage occurred. The attack path spans three layers, and applying outcome-aware scoring with pre-event historical-incidence inputs illustrates the protocol's prioritization across the documented path. Table~\ref{tab:triton} places the Triconex safety controller (L1) first at 3.85, above the engineering workstation (L3) at 3.27 and the DMZ jump host (L4) at 2.34, where the engineering workstation and DMZ jump host are representative path elements rather than documented device inventories, placed at L3 and L4 respectively by the consequence-fallback rule of Algorithm~\ref{alg:assign} at the layer where each node's principal operational role sits, without implying that either governs operator workflows. The controller ranks highest despite the \emph{lowest} historical incidence of the three, because its impact, autonomy, and propagation exposure dominate the geometric mean, and an adversary in control of the safety logic inherits shutdown authority exercised without human review. Its propagation exposure is scored on fan-out to the plant's safety final elements, applied by analogy to the grid-scoped anchor of Table~\ref{tab:anchors_top}, so the level-5 reading is at the aggressive end of that analogy and is subject to the scoring sensitivity noted for the case study. Under the constructed scoring assumptions, the safety controller receives the highest assurance-priority signal among the three nodes because the consequence and authority of a compromise concentrate at the physical-control node rather than at the intermediate access nodes on the attack path. The single-asset row in Table~\ref{tab:retrospective} carries the controller's score, Critical on inherent exposure under both treatments, where using the lower pre-event historical-incidence input moves the recovery-adjusted band from Critical to High while the inherent exposure remains Critical.

\begin{table*}[htbp]
\centering
\footnotesize
\setlength{\tabcolsep}{3pt}
\renewcommand{\arraystretch}{1.1}
\caption{Triton three-node outcome-aware exposure $G_k$, recovery-adjusted priority $P_k$, and exposure tier.}
\label{tab:triton}
\begin{tabular}{l N N N N N N c c c}
\toprule
\headrow
\hdr{Node (layer)} & {\hdr{$I$}} & {\hdr{$T$}} & {\hdr{$S$}} & {\hdr{$A$}} & {\hdr{$\kappa$}} & {\hdr{$R$}} & {\hdr{$G_k$}} & {\hdr{$P_k$}} & \hdr{Exp.\ tier} \\
\midrule
SIS controller (L1) & 5 & 3.00 & 3.67 & 4 & 5 & 2 & 4.06 & {\bfseries 3.85} & \Crit \\
\rowcolor{zebra}
Eng.\ workstation (L3) & 4 & 3.33 & 4.00 & 3 & 3 & 2 & 3.44 & {\bfseries 3.27} & \Highb \\
DMZ jump host (L4) & 3 & 3.33 & 4.00 & 1 & 3 & 3 & 2.61 & {\bfseries 2.34} & \Medb \\
\bottomrule
\end{tabular}
\end{table*}

\textit{SolarWinds and Pipedream.} SolarWinds and SUNBURST, 2020~\cite{cisa_advisory_solarwinds}, enters as a software-distribution compromise that reached U.S. utilities rather than a demonstrated grid-operational incident, scored at L5 with low autonomy for Orion's passive, operator-mediated monitoring, and both treatments place it in the High exposure tier. Pipedream and INCONTROLLER, 2022~\cite{cisa_advisory_pipedream}, is a capability rather than an operational asset, so we score the programmable-controller class it targets, a field-resident controller running plant control logic, which Algorithm~\ref{alg:assign} assigns to L1 consistently with the Triton safety controller rather than to a supervisory layer, with autonomy~4 and a resilience of~3 on the stated assumption, not evidenced per site, that such controllers carry a documented manual fallback exercised occasionally, the Table~\ref{tab:anchors_top} level-3 anchor, rather than inferred from the pre-deployment notification, which supports preventive action but is not fallback evidence. Both treatments place the class in the Critical exposure tier with a High recovery-adjusted band, and the ex-post figure is the lower one only because its contaminated $\mathrm{HAI}$ of 2 scores the interdicted toolkit rather than the controller class.

Under pre-event historical-incidence scoring the three scenarios fall at 3.68, 3.85, and 3.87, within the High recovery-adjusted band and spanning less than the resolution floor, so the recovery-adjusted axis does not distinguish them. On the inherent-exposure axis the Triton and Pipedream controller classes reach the Critical exposure tier, pre-resilience aggregates 4.06 and 4.30, while SolarWinds sits in High at 3.87, and all three also trigger mandatory review under the broad override because each is assigned $\kappa = 5$, so the two-axis reading separates the controller-class scenarios from the software-distribution one. None of the three involved AI in the operational decision path, so an AI-presence dimension would have floored autonomy for each, whereas the authority-based definition scores each on its actual decision authority, at level~4 for the two controller classes and level~2 for the software-distribution platform, so all three retain a non-floor autonomy value and land in the High recovery-adjusted band, illustrating the implementation-neutral reading of Section~\ref{sec:scoring}.

\subsection{Comparison with an Exploitability-Based Baseline}
\label{sec:baseline}
Utilities commonly prioritize remediation with vulnerability scoring, so we compare the retrospective ordering against an asset-level baseline built from CVSS, the Exploit Prediction Scoring System~\cite{epss_paper}, and the CISA Known Exploited Vulnerabilities (KEV) catalog. For each incident class we select a representative disclosed CVE that affects the class's control function and is associated with the documented incident, and read that CVE's CVSS base severity, on the v3.1 vector where available and the v3.0 vector otherwise, and exploitation probability so that the severity and likelihood inputs belong to the same vulnerability, escalate the class to the top band when its representative CVE is known-exploited, following CISA Binding Operational Directive 22-01~\cite{bod2201}, and otherwise order by the product of that CVE's severity and exploitation probability. We apply the baseline to the three documented incident classes, which are real products with public vulnerability records, and not to the constructed case-study assets, which have none. The representative vulnerabilities, with National Vulnerability Database (NVD) CVSS base scores, are CVE-2020-10148 (9.8, v3.1)~\cite{nvd_sunburst} for SolarWinds Orion, CVE-2022-34151 (8.1, v3.1; CISA advisory ICSA-22-314-08 scores 9.4)~\cite{nvd_omron,cisa_omron} for the OMRON controller class, and CVE-2018-8872 (8.1, v3.0)~\cite{nvd_triton,cisa_triconex} for the Triconex safety controller. The NVD CVSS base scores, EPSS values, and KEV membership were recorded on 13 October 2026. The SolarWinds vulnerability had an EPSS of $0.92$ and a KEV listing dated 3 November 2021, while the two controller vulnerabilities had EPSS values of $0.01$ and $0.02$ and no KEV entry, as Table~\ref{tab:baseline} records. All reported values are source and date specific.

\begin{table*}[htbp]
\centering
\footnotesize
\setlength{\tabcolsep}{4pt}
\renewcommand{\arraystretch}{1.2}
\caption{Exploitability-based baseline versus LASER on the three documented incident classes (NVD CVSS base scores; EPSS and KEV snapshot dated 13 October 2026).}
\label{tab:baseline}
\begin{tabular}{l l c c c c c}
\toprule
\headrow
\hdr{Incident class} & \hdr{Listed CVE} & \hdr{CVSS} & \hdr{KEV} & \hdr{EPSS} & \hdr{Baseline} & \hdr{LASER tier} \\
\midrule
SolarWinds Orion (software dist.) & CVE-2020-10148$^{a}$ & 9.8 & Yes & 0.92 & Top (escalated) & High \\
\rowcolor{zebra} Pipedream / OMRON controllers & CVE-2022-34151$^{b}$ & 8.1 & No & 0.01 & Lower & Critical \\
Triton / Triconex safety ctrl. & CVE-2018-8872 & 8.1$^{c}$ & No & 0.02 & Lower & Critical \\
\bottomrule
\end{tabular}

{\footnotesize\raggedright $^{a}$~CVE-2020-10148 is the Orion API bypass (SUPERNOVA); the SUNBURST build compromise has no CVE. $^{b}$~NVD base 8.1; CISA advisory ICSA-22-314-08 scores 9.4. $^{c}$~NVD base 8.1; CISA advisory ICSA-18-107-02 scores 9.0.\par}
\end{table*}

Table~\ref{tab:baseline} reports the result. The SolarWinds Orion vulnerability is listed in the catalog and has documented exploitation in the wild, so the baseline escalates its class to the top band. The listed CVE-2020-10148 is the contemporaneous Orion API-authentication bypass associated with the SUPERNOVA web shell, while the SUNBURST build-system compromise central to the incident carries no CVE at all, which is a structural blind spot of any vulnerability-keyed baseline. The two controller classes carry high-severity vulnerabilities disclosed after each event, but the listed vulnerabilities are not listed in the KEV snapshot used here, since the Triton intrusion exploited a safety-controller zero-day, and CVE-2018-8872 is a documented vulnerability associated with the affected Triconex controller class, which is itself absent from the KEV snapshot, and the Pipedream toolkit was a disclosed controller-targeting capability interdicted before deployment. The KEV and EPSS signals therefore read the listed vulnerability and not the threat scenario, and the three scenarios themselves differ in observed status, with SolarWinds and Triton observed compromises and Pipedream a disclosed capability that was interdicted. The exploitability-based ordering places the software-distribution compromise above the two controller classes, while LASER orders them the other way, placing the two controller classes in the Critical exposure tier and the software-distribution platform in the High tier. Two of the three reordered incident classes sit within one single-input level of the Critical boundary, Triton at $G = 4.06$ with a single-input range of $[3.83, 4.24]$ and SolarWinds at $G = 3.87$ with $[3.37, 4.20]$, while Pipedream at $G = 4.30$ with $[4.06, 4.49]$ does not cross it, so the reversal rests on two near-boundary assignments and is reported as tier-indeterminate rather than as a strict ordering. The reversal follows from the two methods assessing different units. The baseline unit is the disclosed vulnerability and its exploitation record, so it prioritizes disclosed vulnerabilities by severity, exploitation probability, and known-exploitation status, whereas the LASER unit is the asset class and the decision authority and physical consequence a compromise would inherit, so it ranks where a compromise would reach furthest. The reversal reflects this difference in assessment unit rather than the baseline overlooking consequence.

The two methods are therefore complementary rather than competing, and the comparison shows that the two orderings differ, with an exploit-centric ranking not escalating the two high-consequence controller classes, which is a difference between two policy outputs rather than evidence that either ordering is correct. It uses three documented threat scenarios and is illustrative rather than a statistical result.

Table~\ref{tab:baseline} also illustrates the importance of vulnerability-metadata provenance. For CVE-2022-34151 and CVE-2018-8872 the CISA ICS advisories report base severities of $9.4$ and $9.0$, against $8.1$ in the NVD for both, so the same disclosed vulnerability carries materially different severities across sources. These advisory-to-NVD disagreements reflect differences in scoring assumptions and make assurance decisions dependent on externally supplied security information, which extends the supply-chain provenance argument of this paper to the vulnerability metadata itself and motivates recording the scoring source, vector, version, and retrieval date. LASER does not explicitly score or reconcile such disagreements, since opacity enters only as a sub-component of supply-chain exposure; the dual-source reporting in Table~\ref{tab:baseline} preserves their visibility. Substituting the advisory scores changes the baseline magnitudes but not the ordering of the three scenarios under the reported EPSS and KEV snapshot.

\section{Discussion, Limitations, and Future Work}
\label{sec:discussion}
LASER addresses how to compare supply-chain risk across the energy stack when the assurance budget is finite, localizing OWASP, MAESTRO, ATLAS, and NIST and NERC practice rather than replacing them. The threat and opacity dimensions carry wider epistemic uncertainty than the dimensions grounded in enumerable artifacts, since they rest on threat intelligence coverage and vendor disclosure.

\textit{Intended use and development priorities.} LASER is intended as a screening protocol that forms assurance-review cohorts and surfaces evidence gaps. Its outputs should be read as a prioritization signal rather than as a validated estimate of risk. The stability and sensitivity analyses of Section~\ref{sec:stability}, together with the aggregation characterization of Section~\ref{sec:properties} and the local-resolution procedure of Section~\ref{sec:allocation}, address the method analytically, which is a distinct form of evidence from operational validation. Keeping the two separate is what lets the tiers be interpreted correctly. Two conditions set that interpretation. The case study is constructed rather than drawn from a utility inventory, so it illustrates the method rather than establishing a population-level result. The retrospective scores are outcome-aware with pre-event historical-incidence inputs, with each comparability class defined within the study, so each is an application of the protocol rather than a prediction confirmed by outcome. Two development priorities follow. Inter-rater evaluation would quantify the agreement independent analysts reach on the same evidence, where several anchors rest on rubric judgments. Application in real or independently obtained operational-technology environments would test the tiers against field data. Both are the steps that would move LASER from a characterized method toward an operationally validated one. We therefore position this paper as a reference specification and an analytically characterized screening protocol rather than a validated instrument, and we prespecify explicit acceptance criteria for the validation phase. The inter-rater study adopts Krippendorff's $\alpha \ge 0.67$ per dimension and for layer assignment as a minimum agreement threshold, and the expert-panel study adopts Spearman's $\rho \ge 0.70$ and Kendall's $\tau_b \ge 0.50$ between LASER's exposure-tier ordering and an independent practitioner ranking, with assets in the same exposure tier assigned equal ranks and override flags evaluated separately.
\begin{table*}[htbp]
\centering\footnotesize
\setlength{\tabcolsep}{5pt}\renewcommand{\arraystretch}{1.2}
\caption{Limitations, bounding analyses, and resolving studies.}
\label{tab:limits}
\begin{tabular}{p{4.9cm} p{5.4cm} p{4.7cm}}
\toprule
\headrow
\hdr{Limitation} & \hdr{Bounding analysis} & \hdr{Resolving study} \\
\midrule
Assessor reproducibility unestablished & Subjective-dimension sensitivity (Sec.~\ref{sec:stability}) & Inter-rater study ($\alpha \ge 0.67$) \\
Practitioner concordance unestablished & Analytical characterization (Secs.~\ref{sec:properties}, \ref{sec:allocation}) & Expert-panel study ($\rho \ge 0.70$, $\tau_b \ge 0.50$) \\
Operational utility unestablished & Illustrative applications (Sec.~\ref{sec:cases}) & Utility pilot evaluating decision usefulness \\
Weight choice & Dirichlet weight-space (Table~\ref{tab:robust}) & Weight elicitation (AHP/Delphi) \\
Encoding and floor calibration & Recalibration and floor sweeps (Sec.~\ref{sec:stability}) & Field calibration of anchors \\
Dimension overlap & Consequence-architecture ablation (Table~\ref{tab:ablation}) & Preference elicitation \\
Static propagation proxy & Weight-reduction (Sec.~\ref{sec:scoring}) and graph-centrality check (Sec.~\ref{sec:properties}) & Maintained real-time topological measure \\
Availability-only recovery & Integrity caveat above & Compromise-typed $\delta_m$ extension \\
Control cost and feasibility unmodeled & Review-burden figures (Sec.~\ref{sec:veto}) & Control-allocation model \\
\bottomrule
\end{tabular}
\end{table*}

The measurement and threshold model of Sections~\ref{sec:measurement} and~\ref{sec:properties} rests on modeling choices that condition how the scores are read. The geometric aggregation requires the stipulated numeric encoding of each level and the interval-scale interpretation of its logarithms rather than ordinal meaning alone, an assumption that is defensible for the dimensions anchored to counts, SAIDI bands, and logarithmic fan-out but weaker for opacity and for the corroboration judgment inside propagation exposure, and the scale floor is a disclosed value-model parameter whose effect Section~\ref{sec:measurement} reports rather than a measured zero. Calibration of the softer anchors against field data remains to be done, and the tier thresholds and the resilience bound are normative design choices that provide an interpretable reference rather than boundaries calibrated to operational loss.

The structure of the aggregate has properties that bound its interpretation and point to concrete extensions. The consequence-bearing dimensions of operational impact, autonomy, and propagation exposure are statistically correlated, which does not establish preferential dependence, so preferential separability remains an untested modeling assumption, and their multiplicative combination may weight a shared consequence pathway more than once, an effect a causal-hierarchy formulation that subordinated autonomy and propagation to impact would reduce at the cost of the counterfactual reading adopted here. The resilience discount is a single multiplicative modifier that represents recovery of availability and may overstate the relief available against a stealthy integrity compromise whose effect has already propagated, and conditioning recovery on the compromise type is left to future work, as is the propagation of recovery-evidence uncertainty, since the single-input neighborhood of Section~\ref{sec:allocation} holds the resilience level fixed. A concrete form of this extension indexes the discount by compromise mode $m\in\{\text{availability},\text{integrity}\}$, writing $\delta_m(R_{k,m})$ with $\delta_{\text{integrity}}=1$ unless integrity-specific recovery such as verified rollback or retraining is evidenced; applied to the FL aggregator, availability failover at $R=4$ gives no integrity credit, so $P_k=G_k=4.32$ against a poisoned-model compromise. Threat pressure and supply-chain exposure are composite constructs whose sub-components differ in currency and in controllability, so their construct validity remains unestablished and only their sensitivity to sub-component weighting is examined in Section~\ref{sec:stability}, and the supply-chain dimensions drove no operational tier in the case study, their screening value appearing only in the single typed opacity escalation of Section~\ref{sec:cases}, so whether they are decisive across a broad asset population is unestablished. Two properties bear on operational use: the broad override escalates $48.8\%$ of uniformly enumerated profiles, so the review burden it would impose on a real asset population is unknown; and because within-tier ties are resolved as connected components, a tie cohort can link assets through intermediate ties that the endpoints alone would not support. Neither invalidates the screen, but both affect its practical workload. The framework also does not model the cost or effectiveness of controls, so an asset can top the queue even when no available control shifts any of its dimensions, which bounds how directly the ranking translates into action; and the method has not been shown to change any assurance decision or outcome, which only an operational study can establish. Inter-rater evaluation and operational-technology pilots remain the primary validation priorities, with a global variance-based sensitivity analysis and a topology-aware propagation measure that replaces the static fan-out count by graph-centrality on the dependency network as secondary technical extensions. The scoring anchors are instantiated for the US regulatory context, drawing on SAIDI, NERC TPL-001, and the CISA KEV catalog, so porting the framework to another jurisdiction requires re-pointing the external anchors to the local equivalents.

\section{Conclusion}
\label{sec:conclusion}
LASER is an asset-level, layer-localized protocol for screening supply-chain assurance priorities in critical energy systems. It combines constructed-scale anchors recorded with their evidence class, a weighted geometric inherent-exposure aggregate that sets the governing tier, a bounded recovery modifier that refines within-tier recovery-improvement priority, and a separate non-compensatory review trigger, and its authority-based autonomy dimension applies equally to AI-enabled and conventional automation. We propose and illustrate the framework rather than validate it, and the stability and sensitivity analyses are properties of the aggregation and the constructed profiles, not evidence of operational validity. The method is intended to form assurance-review cohorts, surface evidence gaps, and route escalation cases, not to estimate compromise probability or optimize investment. Comparison with an exploitability-based baseline on the documented threat scenarios illustrates where the layered, consequence-based ordering differs from exploit-centric prioritization, a difference between two policy outputs rather than evidence that either ordering is correct. Independent inter-rater evaluation and validation in utility settings are necessary before operational use.

\vspace{6pt}

\authorcontributions{Conceptualization, methodology, software, formal analysis, validation, visualization, and writing---original draft, S.M.Z.U.R.; writing---review and editing, and supervision, S.R. and V.K.S. All authors have read and agreed to the published version of the manuscript.}
\funding{This research received no external funding.}
\dataavailability{This study analyzed publicly available vulnerability records from the NVD, EPSS, and CISA KEV catalog, read on 13 October 2026 as described in Section~\ref{sec:baseline}; the remaining analyses are deterministic enumerations and seed-fixed simulations of the scoring rule described in the paper, and no new datasets were generated.}
\conflictsofinterest{The authors declare no conflicts of interest.}

\reftitle{References}
\balance

\end{document}